\documentclass[a4paper,fleqn]{cas-sc}

\usepackage[numbers,sort&compress]{natbib}
\usepackage[T1]{fontenc}
\usepackage{amsmath}
\usepackage{graphicx}
\usepackage{braket}
\usepackage{amssymb}
\usepackage{multirow}
\usepackage{booktabs}
\usepackage{tabularx}
\usepackage{algorithm}
\usepackage{algpseudocode}
\usepackage{microtype}
\usepackage{xurl}
\hypersetup{colorlinks=true,linkcolor=blue,citecolor=blue,urlcolor=blue}

\def\tsc#1{\csdef{#1}{\textsc{\lowercase{#1}}\xspace}}
\tsc{WGM}
\tsc{QE}

\begin{document}
\let\WriteBookmarks\relax
\def\floatpagepagefraction{1}
\def\textpagefraction{.001}

\shorttitle{Kepler-assisted inverse trajectory enumeration}    

\shortauthors{T. Chen \textit{et al.}}

\title [mode = title]{Kepler-assisted inverse trajectory enumeration: An exact-Jacobian boundary-value solver for semiclassical strong-field ionization}  



%

\author[1]{Tao Chen}[orcid=0009-0001-8800-5898]



\ead{ct-2401211775@sjtu.edu.cn}


\credit{Conceptualization, Methodology, Software, Validation, Formal analysis, Investigation, Visualization, Writing - original draft, Writing - review \& editing}

\affiliation[1]{organization={State Key Laboratory of Dark Matter Physics, Key Laboratory for Laser Plasmas (Ministry of Education) and School of Physics and Astronomy, Shanghai Jiao Tong University},
            citysep={}, 
            city={Shanghai}, 
            postcode={200240}, 
            country={China}}

\author[1]{Yang Li}

\cormark[1]


\ead{liyang22@sjtu.edu.cn}


\credit{Supervision, Funding acquisition, Writing - review \& editing}

\author[1]{Feng He}

\cormark[1]

\ead{fhe@sjtu.edu.cn}

\credit{Resources, Supervision, Funding acquisition, Writing - review \& editing}


\cortext[1]{Corresponding authors}



\begin{abstract}
Evaluating semiclassical photoelectron momentum distributions (PMDs) in strong-field ionization requires finding all classical trajectories reaching each target final momentum. We present Kepler-assisted inverse trajectory enumeration (KITE), a multi-branch boundary-value solver combining analytical Coulomb-tail asymptotics with exact-Jacobian root finding. Differentiating the hyperbolic Kepler map analytically gives the asymptotic momentum, regularized Coulomb phase, and sensitivity matrices in $\mathcal{O}(1)$ operations, removing $\mathcal{O}(t^{-1})$ cutoff errors and speeding up post-pulse evaluation by over two orders of magnitude. KITE also separates the fixed-exit Van Vleck-Gutzwiller stability matrix from the total Newton Jacobian, using a nonautonomous flow identity to include implicit release-time and tunnel-exit variations algebraically without finite-difference evaluations and restore quadratic convergence. Density-based clustering, trust-region dogleg steps, and deduplication identify interfering orbits without \textit{a priori} classification, while symmetry deflation recovers out-of-plane trajectories in reflection-symmetric three-dimensional fields. In a two-cycle hydrogen test ($1.739\times10^7$ refinements), $97.12\%$ converge, with Newton-converged runs taking a median of two iterations. Benchmarks against three-dimensional time-dependent Schr\"odinger equation simulations for H, He, and Ar reproduce rescattering plateaus, phase-sensitive diffraction minima, and non-axisymmetric PMDs, achieving $1.68$-fold and $10.1$-fold planar-orbit wall-clock speedups in circularly polarized H and counterrotating bicircular He.
\end{abstract}


\begin{highlights}
\item Analytical Kepler derivatives remove long-time Coulomb-tail ODE integration.
\item Exact total Jacobian via a flow identity restores quadratic convergence.
\item DBSCAN clustering and dogleg steps identify interfering rescattering orbits.
\item Symmetry-deflated root finding recovers 3D out-of-plane saddle trajectories.
\item Benchmarks against 3D TDSE show up to $10.1\times$ planar-orbit wall-clock speedup.
\end{highlights}


\maketitle

\section{Introduction}
Photoelectron momentum distributions (PMDs) generated by strong-field ionization provide a sensitive probe of ultrafast electron dynamics. In the PMD, interference between direct and rescattered electron trajectories encodes subcycle ionization dynamics and information about the parent-ion structure~\cite{RevModPhys.81.163,Corkum2007,PhysRevLett.71.1994,PhysRevLett.71.3770}, which forms the basis of photoelectron holography and laser-induced electron diffraction~\cite{doi:10.1126/science.1198450,PhysRevLett.100.013903,Blaga2012,Pullen2015}. Semiclassical quantum-orbit approaches are particularly valuable, not only because they calculate the PMD accurately, but also because they express the PMD as a coherent sum over classical trajectories, directly linking interference fringes to specific electron pathways. Starting from the saddle-point strong-field approximation (SFA)~\cite{Keldysh1964,F.H.M.Faisal_1973,PhysRevA.22.1786}, several trajectory methods have been developed to include the ionic potential during continuum propagation, including, to name a few, the Coulomb-corrected SFA (CCSFA)~\cite{PhysRevLett.105.253002,PhysRevE.94.053310}, the quantum trajectory Monte Carlo method~\cite{PhysRevLett.112.113002}, the semiclassical two-step model~\cite{PhysRevA.94.013415}, and the Coulomb quantum-orbit SFA~\cite{PhysRevA.92.043407}. Comprehensive reviews of these methods can be found in Refs.~\cite{V_Popruzhenko_2014,FigueiradeMorissonFaria_2020}.

Direct numerical solutions of the three-dimensional time-dependent Schr\"odinger equation (TDSE) provide accurate benchmarks for these semiclassical methods~\cite{BauerKoval2006,Patchkovskii2016,ZHANG2023108787}, but the computational cost becomes increasingly expensive at long laser wavelengths and when cylindrical symmetry is broken. Due to the highly non-perturbative nature of strong-field ionization, tracking an ionizing wave packet over large excursion distances requires both an extended radial box and a high angular-momentum cutoff. In the standard B-spline and spherical-harmonic discretization used in this work~\cite{Bachau2001,ZHANG2023108787}, the required radial box size scales as $r_{\max}\propto A_0t_f$ and the angular-momentum cutoff is estimated as $l_{\max}\simeq(I_p+2.5A_0^2)/\omega$, where $A_0$ is the peak vector potential, $t_f$ is the pulse duration, $I_p$ is the ionization potential, and $\omega$ is the laser carrier frequency. At fixed peak intensity and number of optical cycles, both $A_0$ and $t_f$ grow linearly with wavelength, $A_0\propto\lambda$ and $t_f\propto\lambda$. Keeping the spatial and temporal grid spacings fixed therefore requires $N_r\propto\lambda^2$ radial basis functions and $N_t\propto\lambda$ time steps. In the long-wavelength regime, $l_{\max}\propto\lambda^3$, and for non-axisymmetric laser fields retaining all coupled magnetic quantum numbers $m$ introduces $(l_{\max}+1)^2$ angular channels (whereas $m=0$ cylindrical symmetry requires only $l_{\max}+1$). Assuming the cost per time step scales linearly with the basis size, the total computational cost for a non-axisymmetric field scales as
\begin{equation}
    W_{\mathrm{TDSE}}\propto N_tN_r(l_{\max}+1)^2
    =\mathcal{O}(\lambda^9).
    \label{eq:tdse_scaling}
\end{equation}
Even when surface-flux methods reduce the radial box size~\cite{TaoScrinzi2012,MosertBauer2016}, the $(l_{\max}+1)^2\propto\lambda^6$ angular-channel coupling in non-axisymmetric fields remains costly. Although this estimate depends on the numerical discretization and propagation algorithm, it illustrates the rapid increase in computational cost and motivates complementary trajectory-based methods that evaluate continuum spectra directly in momentum space.

In the mixed coordinate-momentum Van Vleck-Gutzwiller (VVG) path-integral formulation~\cite{doi:10.1073/pnas.14.2.178,10.1063/1.1705112,Littlejohn1992}, evaluating the ionization amplitude on a final-momentum grid requires solving a nonlinear boundary-value (inverse) problem. Specifically, for each target momentum $\mathbf{p}_{\mathrm{target}}$, one must find all initial momenta $\mathbf{p}_0$ that satisfy $\mathbf{p}_{\infty}(\mathbf{p}_0)=\mathbf{p}_{\mathrm{target}}$. This initial-to-final momentum map is generally nonlinear and many-to-one, and the number of contributing trajectories is unknown \textit{a priori} and can vary substantially across momentum space. Close encounters with the ionic core can produce strong sensitivity to initial conditions, while neighboring trajectory branches merge near caustics, where the standard VVG prefactor becomes singular. Moreover, reproducing interference fringes accurately also requires consistent classical actions, stability determinants, and Maslov indices~\cite{PhysRevLett.124.153202}. 

Forward Monte Carlo shooting with histogram binning avoids explicit solution of this inverse problem. However, strong defocusing along rescattering trajectories makes high-energy momentum regions sparsely populated, leading to substantial sampling noise even with very large trajectory ensembles~\cite{PhysRevA.108.033114}. Hybrid shoot-and-refine methods mitigate this limitation by using forward trajectory sampling to generate initial guesses for local root finding. Density-based clustering groups candidate trajectories in initial-condition space without assuming orbit classes in advance~\cite{PhysRevLett.124.153202}, and iterative refinement then converges each candidate onto the target momentum grid~\cite{PhysRevA.108.033114,Carlsen_2024}. Nevertheless, extending such methods to large multidimensional momentum grids presents two major numerical bottlenecks. First, in the long-range $1/r$ Coulomb tail, truncating numerical integration of the trajectory and variational equations at a finite cutoff time $t_{\mathrm{cut}}$ leaves a slow $\mathcal{O}(t_{\mathrm{cut}}^{-1})$ error while consuming most of the propagation time. Second, because the initial condition is determined by the tunneling saddle-point equations, varying $\mathbf{p}_0$ implicitly shifts both the ionization release time and the tunnel-exit position. The fixed-exit stability matrix entering the VVG prefactor therefore differs from the total Jacobian required by Newton's method: using the fixed-exit matrix in place of the total Jacobian reduces the convergence rate from quadratic to linear, whereas approximating the total Jacobian by finite differences multiplies the number of trajectory integrations per step.

In this paper, we present Kepler-assisted inverse trajectory enumeration (KITE), an exact-Jacobian boundary-value solver designed to address these computational bottlenecks. First, by differentiating the hyperbolic Kepler momentum map analytically, we map the end-of-pulse phase-space state and sensitivity matrices directly to $t\to\infty$ in $\mathcal{O}(1)$ operations, together with the closed-form regularized Coulomb phase. Second, we use a variational identity for nonautonomous Hamiltonian flows to include the implicit release-time and tunnel-exit variations algebraically in the exact total Jacobian, reusing the same propagated variational matrix that gives the fixed-exit VVG stability determinant. Third, we combine density-based clustering, trust-region Newton-dogleg steps, and root deduplication into an automated multi-branch solver; for planar laser fields and reflection-symmetric potentials, a symmetry-deflated residual further recovers three-dimensional out-of-plane saddle trajectories. Because target grid points and initial guesses decouple after forward binning, the solver parallelizes naturally and restricts numerical ordinary differential equation (ODE) integration to the finite-time laser pulse and short-range core region.

We test each numerical ingredient through Jacobian-consistency, trust-region, and Coulomb-tail accuracy and timing benchmarks, and validate PMDs against three-dimensional TDSE simulations for hydrogen, helium, and argon in linearly polarized, circularly polarized, and counterrotating bicircular two-color fields. The remainder of the paper is organized as follows. Section~\ref{sec: theory} formulates the inverse problem, derives the analytical Kepler derivatives and exact total Jacobian, and describes the clustering-and-refinement algorithm. Section~\ref{sec: results} presents numerical benchmarks and TDSE comparisons, and Section~\ref{sec: conclusion} summarizes our conclusions. Atomic units ($\hbar = e = m_e = 1$) are used throughout unless stated otherwise.

\section{Mathematical formulation and numerical methodology \label{sec: theory}}
\begin{figure}[tbp]
\centering
\includegraphics[width=\linewidth]{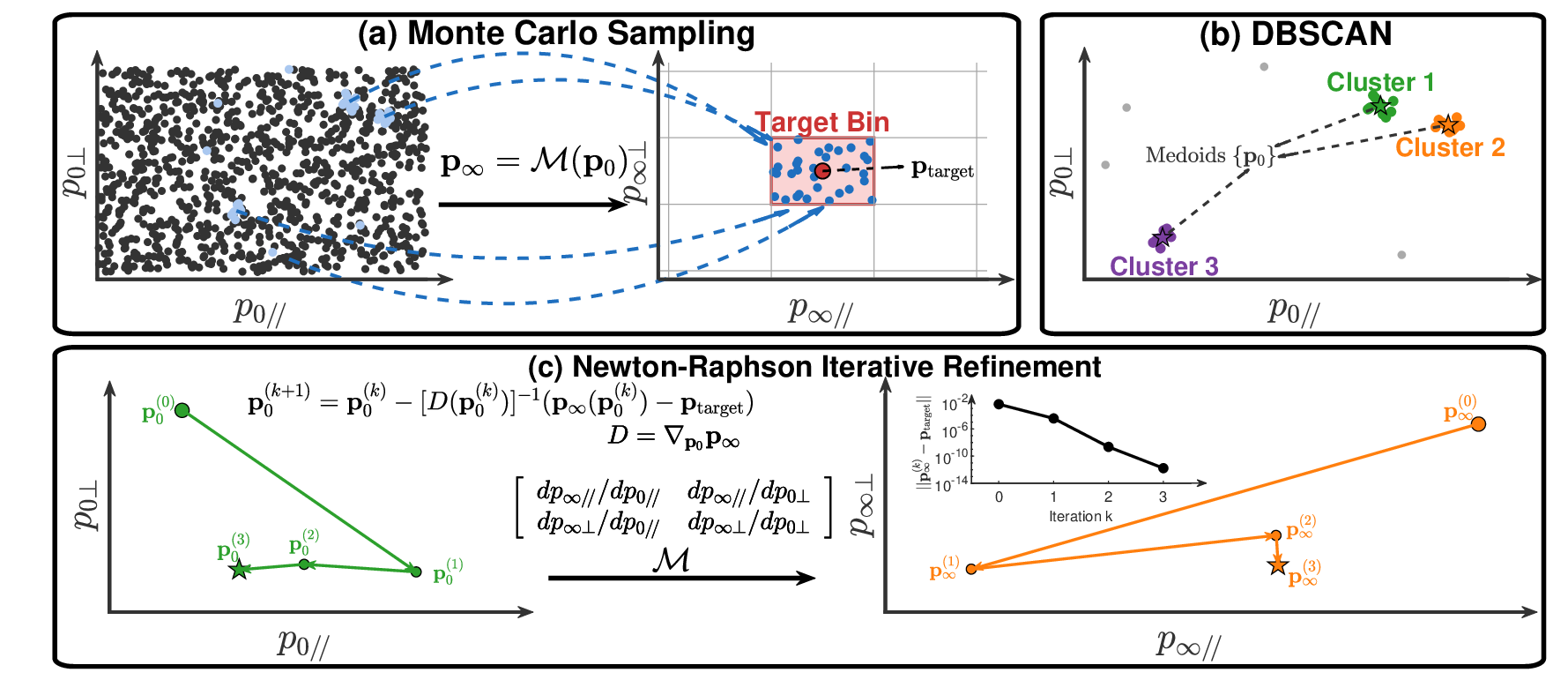}
\caption{Workflow of KITE for multi-branch inverse trajectory enumeration. (a) Forward Monte Carlo sampling with analytical Kepler matching populates final-momentum bins via the nonlinear map $\mathbf{p}_{\infty}=\mathcal{M}(\mathbf{p}_0)$. (b) Within each bin, DBSCAN groups initial momenta from trajectory families of different sampling densities and selects cluster medoids as initial guesses. (c) Exact-Jacobian Newton-dogleg iterations converge each initial guess onto $\mathbf{p}_{\mathrm{target}}$, followed by root deduplication.}
\label{scheme}
\end{figure}

Figure~\ref{scheme} outlines the workflow of KITE. In Sec.~\ref{subsec:model}, we write the forward trajectory model as a three-step map and state the resulting multi-branch boundary-value problem together with its main numerical difficulties. We then derive the analytical derivatives of the Kepler map in Sec.~\ref{subsec:kepler}, construct the exact total Jacobian for Newton refinement in Sec.~\ref{subsec:inverse}, introduce the symmetry-deflated residual for out-of-plane trajectories in Sec.~\ref{subsec:deflation}, and describe the clustering-and-refinement procedure in Sec.~\ref{subsec:algorithm}.

\subsection{Mathematical model of the multi-branch inverse problem \label{subsec:model}}
We consider a single active electron in an atomic potential $V(\mathbf{r})=-Z/r+\delta V(r)$ interacting with a finite laser pulse with vector potential $\mathbf{A}(t)$ on $[0,t_f]$ and electric field $\mathbf{E}(t)=-\partial_t\mathbf{A}(t)$. Here $Z>0$ is the asymptotic ionic charge and the short-range core potential $\delta V(r)$ decays faster than $r^{-2}$ at large distances. Within the dipole approximation, the quantum dynamics follows the velocity-gauge TDSE,
\begin{equation}
    \mathrm{i}\frac{\partial}{\partial t}\ket{\psi(t)}=H(t)\ket{\psi(t)},
    \qquad
    H(t)=\frac{\mathbf{p}^2}{2}+V(\mathbf{r})+\mathbf{p}\cdot\mathbf{A}(t)+\frac{\mathbf{A}^2(t)}{2},
    \label{TDSE}
\end{equation}
starting from an initial bound state $\ket{\psi_0}$ with ionization potential $I_p$. In the mixed initial-coordinate, final-momentum ($\mathbf{r}_0=\mathbf{0}\to\mathbf{p}_{\infty}$) path-integral formulation, applying the saddle-point approximation over both ionization time and phase space~\cite{doi:10.1073/pnas.14.2.178,10.1063/1.1705112,Littlejohn1992,10.1063.1.1703636,PhysRevLett.124.153202,PhysRevLett.121.143201,PhysRevA.105.053115} expresses the ionization amplitude at a target momentum $\mathbf{p}_{\mathrm{target}}\in\mathbb{R}^3$ as a coherent sum over classical trajectories $s\in\mathcal{S}(\mathbf{p}_{\mathrm{target}})$:
\begin{equation}
    M(\mathbf{p}_{\mathrm{target}}) = -\mathrm{i}\sum_{s\in\mathcal{S}(\mathbf{p}_{\mathrm{target}})}
    \mathcal{W}_s(\mathbf{p}_{0,s})\,\frac{e^{\mathrm{i}S_s-\mathrm{i}\pi\nu_s/2}}{\sqrt{|J_{\infty,s}|}},
    \label{semi_amp}
\end{equation}
and the PMD is given by $|M(\mathbf{p}_{\mathrm{target}})|^2$. Here,
\begin{equation}
    \mathcal{W}_s(\mathbf{p}_{0,s}) = \sqrt{\frac{2\pi\mathrm{i}}{\left.\partial^2 S/\partial t'^2\right|_{t'=t_s}}}\,
    \bra{\mathbf{p}_{0,s}+\mathbf{A}(t_s)}\mathbf{r}\cdot\mathbf{E}(t_s)\ket{\psi_0}
\end{equation}
is the tunneling prefactor evaluated in the length gauge using hydrogenlike initial states~\cite{PhysRevA.55.3760,PhysRevA.72.023415,ggyg-2vr9}, $S_s$ is the classical action, $J_{\infty,s}$ is the asymptotic VVG stability determinant, and $\nu_s\in\mathbb{Z}$ is the Maslov index.

To state the inverse problem explicitly, we write the forward map from an initial canonical momentum $\mathbf{p}_0\in\mathbb{R}^3$ and saddle-branch index $b\in\{1,\ldots,N_b\}$ to the asymptotic momentum $\mathbf{p}_{\infty}$ as a composition of three steps:
\begin{equation}
    \mathcal{M}_b = \mathbf{K}\circ\boldsymbol{\varphi}_{t_m,t_0}\circ\mathcal{I}_b : \mathbb{R}^3 \to \mathbb{R}^3,
    \qquad
    \mathbf{p}_0 \mapsto \mathbf{p}_{\infty}.
    \label{eq:composite_map}
\end{equation}

\paragraph{1. Tunneling initial conditions $\mathcal{I}_b$}
For a given $\mathbf{p}_0$, the complex ionization time $t_s = t_{s,b}(\mathbf{p}_0)\in\mathbb{C}$ ($\mathrm{Im}\,t_s>0$) is the $b$th physical root of the SFA saddle-point equation
\begin{equation}
    \frac{[\mathbf{p}_0+\mathbf{A}(t_s)]^2}{2}=-I_p, \label{saddle-equation}
\end{equation}
where $V(\mathbf{r})$ is neglected under the tunneling barrier. Along the standard two-step complex-time contour~\cite{PhysRevA.93.043408,PhysRevA.98.063423}, sub-barrier motion at constant canonical momentum $\mathbf{p}_0$ from $t_s$ to the real release time $t_0=\mathrm{Re}\,t_s$ defines the initial-condition map $\mathcal{I}_b(\mathbf{p}_0)=(t_0(\mathbf{p}_0),\mathbf{r}_e(\mathbf{p}_0),\mathbf{p}_0)$, with the real tunnel-exit coordinate
\begin{equation}
    \mathbf{r}_{e}(\mathbf{p}_0)=\mathrm{Re}\left[\int_{t_s}^{t_0}[\mathbf{p}_0+\mathbf{A}(\tau)]\,d\tau\right]. \label{tunnel_exit}
\end{equation}
Taking the real part of the exit coordinate avoids branch-cut ambiguities of $V(\mathbf{r})$ at complex positions during continuum propagation while keeping the complex sub-barrier action $S_{\mathrm{sub}}=I_p t_s - \frac{1}{2}\int_{t_s}^{t_0}[\mathbf{p}_0+\mathbf{A}(\tau)]^2\,d\tau$.

\paragraph{2. Continuum Hamiltonian and variational propagation $\boldsymbol{\varphi}_{t_m,t_0}$}
Starting from $\mathbf{z}_0=(\mathbf{r}_e^T,\mathbf{p}_0^T)^T$ at $\tau=t_0$, the electron state $\mathbf{z}(\tau)=(\mathbf{r}(\tau)^T,\mathbf{p}(\tau)^T)^T$ is propagated to a finite matching time $t_m\ge t_f$ in the asymptotic Coulomb region via Hamilton's equations,
\begin{equation}
    \dot{\mathbf{r}}=\mathbf{p}+\mathbf{A}(\tau),
    \qquad
    \dot{\mathbf{p}}=-\nabla V(\mathbf{r}),
\end{equation}
accumulating the continuum action $S_{\mathrm{cont}}=-\int_{t_0}^{t_m}[\mathbf{r}\cdot\dot{\mathbf{p}}+H(\mathbf{r},\mathbf{p},\tau)]\,d\tau$. Under the real-exit convention, the VVG stability prefactor describes the spreading of the continuum trajectory bundle at fixed $(t_0,\mathbf{r}_e)$:
\begin{equation}
    \mathbf{R}(\tau)=\left.\frac{\partial\mathbf{r}(\tau)}{\partial\mathbf{p}_0}\right|_{t_0,\mathbf{r}_e},\qquad
    \mathbf{P}(\tau)=\left.\frac{\partial\mathbf{p}(\tau)}{\partial\mathbf{p}_0}\right|_{t_0,\mathbf{r}_e}.
    \label{eq:real_exit_bundle}
\end{equation}
These $3\times 3$ sensitivity matrices satisfy the Jacobi variational equations along $\mathbf{z}(\tau)$,
\begin{equation}
    \dot{\mathbf{R}}(\tau)=\mathbf{P}(\tau),
    \qquad
    \dot{\mathbf{P}}(\tau)=-\mathbf{H}_V(\tau)\mathbf{R}(\tau),
    \qquad
    \mathbf{R}(t_0)=\mathbf{0},\quad \mathbf{P}(t_0)=\mathbf{I},
    \label{eq:jacobi_matrix_R}
\end{equation}
where $\mathbf{H}_V(\tau)=\left.\nabla\nabla V(\mathbf{r})\right|_{\mathbf{r}=\mathbf{r}(\tau)}$ is the Hessian of the potential. Whenever $J(\tau)=\det\mathbf{P}(\tau)$ passes through zero at a focal point $\tau_i$ with $m$ linearly independent null vectors $\mathbf{P}(\tau_i)\mathbf{d}^{(k)}=\mathbf{0}$ and position variations
\begin{equation}
    \mathbf{u}^{(k)}(\tau_i)=\mathbf{R}(\tau_i)\mathbf{d}^{(k)},
    \qquad k=1,\ldots,m, \label{zero_mode_postion}
\end{equation}
the Maslov index (starting from $\nu(t_0)=0$ since $J(t_0)=1$) jumps by the signature of the $m\times m$ matrix $\boldsymbol{\Pi}(\tau_i)$~\cite{LEVIT1978223}:
\begin{equation}
    \nu(t)=\sum_{\tau_i < t}\operatorname{signature}\boldsymbol{\Pi}(\tau_i),
    \qquad
    \Pi_{nm}(\tau_i)=\mathbf{u}^{(n)}(\tau_i)\cdot\mathbf{H}_V(\tau_i)\mathbf{u}^{(m)}(\tau_i).
\end{equation}
For a nondegenerate crossing, $\operatorname{signature}\boldsymbol{\Pi}(\tau_i)$ is the number of positive eigenvalues minus the number of negative eigenvalues of $\boldsymbol{\Pi}(\tau_i)$, which reduces to $\operatorname{sgn}\Pi_{11}(\tau_i)$ at an ordinary ($m=1$) focal point.

\paragraph{3. Asymptotic Coulomb map $\mathbf{K}$}
For $\tau>t_m$, where $\mathbf{A}(\tau)=\mathbf{0}$ and $V(\mathbf{r})=-Z/r$, an unbound electron with energy $E>0$ moves along a field-free Kepler hyperbola to its asymptotic momentum $\mathbf{p}_{\infty}=\mathbf{K}(\mathbf{z}(t_m))=\lim_{t\to\infty}\mathbf{p}(t)$, acquiring the regularized post-pulse Coulomb phase $\Phi_f$ (so that $S_s=S_{\mathrm{sub}}+S_{\mathrm{cont}}+\Phi_f$) and the asymptotic stability determinant $J_{\infty}=\lim_{t\to\infty}\det\mathbf{P}(t)$.

\paragraph{Statement of the inverse problem and numerical challenges}
Given a final-momentum grid $\Omega_p\subset\mathbb{R}^3$, evaluating Eq.~\eqref{semi_amp} requires finding, for each grid point $\mathbf{p}_{\mathrm{target}}\in\Omega_p$, all initial conditions in the solution set
\begin{equation}
        \mathcal{S}(\mathbf{p}_{\mathrm{target}}) = \Big\{(\mathbf{p}_0,b)\in\mathbb{R}^3\times\{1,\ldots,N_b\} \;\Big|\; E_b(\mathbf{p}_0)>0,
        \mathbf{F}_b(\mathbf{p}_0)\equiv\mathcal{M}_b(\mathbf{p}_0)-\mathbf{p}_{\mathrm{target}}=\mathbf{0}\Big\}.
    \label{eq:inverse_problem_set}
\end{equation}
Solving Eq.~\eqref{eq:inverse_problem_set} across $10^5$-$10^6$ grid points involves four main numerical difficulties:
\begin{enumerate}
    \item \textit{Many-to-one mapping and unknown branch count}: $\mathcal{M}_b$ is strongly nonlinear and non-invertible; the number of roots $|\mathcal{S}(\mathbf{p}_{\mathrm{target}})|$ is not known in advance and changes discontinuously across caustics.
    \item \textit{Sensitivity of rescattering orbits}: close collisions with the ionic core produce large derivatives $\|\partial\mathcal{M}_b/\partial\mathbf{p}_0\|\gg 1$, which shrink local Newton basins of attraction and make rescattering bins orders of magnitude sparser than direct-ionization bins under uniform forward sampling.
    \item \textit{Slow $\mathcal{O}(t^{-1})$ convergence in the Coulomb tail}: evaluating $\mathbf{K}$ and $J_{\infty}$ by numerical ODE integration up to a finite time $t_{\mathrm{cut}}$ leaves an $\mathcal{O}(t_{\mathrm{cut}}^{-1})$ truncation error that is especially large for low-energy electrons ($E\to 0^+$).
    \item \textit{Difference between the root-finding Jacobian and the VVG stability matrix}: differentiating $\mathcal{M}_b(\mathbf{p}_0)$ in Newton's method acts through the tunneling initial conditions $\mathcal{I}_b(\mathbf{p}_0)$, so the total Jacobian $\mathbf{D}=d\mathcal{M}_b/d\mathbf{p}_0$ differs systematically from the fixed-exit stability matrix $\mathbf{B}_p=(\partial\mathbf{p}_{\infty}/\partial\mathbf{p}_0)|_{t_0,\mathbf{r}_e}$.
\end{enumerate}
The next four subsections address each of these difficulties.

\subsection{Analytical derivatives of the Kepler map \label{subsec:kepler}}
To avoid $\mathcal{O}(t_{\mathrm{cut}}^{-1})$ truncation errors and long-time ODE integration in the Coulomb tail, KITE evaluates both the asymptotic momentum map $\mathbf{K}$ and its derivatives analytically. For a pure Coulomb potential $V(\mathbf{r})=-Z/r$, matching is performed directly at the end of the pulse $t_f$ with $(\mathbf{r}_f,\mathbf{p}_f)=(\mathbf{r}(t_f),\mathbf{p}(t_f))$ (we omit the branch index $b$ below for brevity). Any escaping trajectory with $E>0$ follows a Kepler hyperbola determined by its conserved energy, angular momentum, and Laplace-Runge-Lenz vector,
\begin{equation}
    E=\frac{\mathbf{p}_f^2}{2}-\frac{Z}{r_f},\qquad
    \mathbf{L}=\mathbf{r}_f\times\mathbf{p}_f,\qquad
    \mathbf{a}=\mathbf{p}_f\times\mathbf{L}-\frac{Z}{r_f}\mathbf{r}_f,
    \label{conserved quantity}
\end{equation}
from which the asymptotic momentum follows in closed form:
\begin{equation}
    \mathbf{p}_{\infty} = \mathbf{K}(\mathbf{r}_f,\mathbf{p}_f) = A(\mathbf{L}\times\mathbf{a}) + B\mathbf{a},
    \label{kepler}
\end{equation}
where $p_{\infty}=\sqrt{2E}$, $G=Z^2+p_{\infty}^2L^2$, $A=p_{\infty}^2/G$, and $B=-Zp_{\infty}/G$. Note that Eq.~\eqref{kepler} retains the explicit $Z$ factors in $G$ and $B$ so that $|\mathbf{p}_{\infty}|=p_{\infty}$ holds for any asymptotic charge $Z>0$ (e.g., multiply charged ions or effective core charges), whereas formulas in the literature are often specialized to $Z=1$ or carry over the $Z=1$ prefactors~\cite{Shvetsov2021,PhysRevA.94.013415,Zhu2025}.

Instead of integrating Eq.~\eqref{eq:jacobi_matrix_R} numerically to large times, we obtain the asymptotic fixed-exit stability matrix from the end-of-pulse sensitivity matrices via the chain rule:
\begin{equation}
    \left.\frac{\partial \mathbf{p}_{\infty}}{\partial \mathbf{p}_0}\right|_{t_0,\mathbf{r}_e} = \mathbf{K}_r\mathbf{R}(t_f) + \mathbf{K}_p\mathbf{P}(t_f),
    \label{eq:asymptotic_jacobian}
\end{equation}
where $\mathbf{K}_r\equiv\partial\mathbf{p}_{\infty}/\partial\mathbf{r}_f$ and $\mathbf{K}_p\equiv\partial\mathbf{p}_{\infty}/\partial\mathbf{p}_f$. Differentiating Eq.~\eqref{kepler} analytically with respect to $\mathbf{r}_f$ and $\mathbf{p}_f$ gives the $3\times 3$ Jacobian matrices
\begin{equation}
    \mathbf{K}_r = \frac{\partial \mathbf{p}_{\infty}}{\partial \mathbf{r}_f} = (\mathbf{L}\times\mathbf{a})(\nabla_{\mathbf{r}_f}A)^T+A\nabla_{\mathbf{r}_f}(\mathbf{L}\times\mathbf{a})
                                                         + \mathbf{a}(\nabla_{\mathbf{r}_f}B)^T+B\nabla_{\mathbf{r}_f}\mathbf{a},
\end{equation}
\begin{equation}
    \mathbf{K}_p = \frac{\partial \mathbf{p}_{\infty}}{\partial \mathbf{p}_f} = (\mathbf{L}\times\mathbf{a})(\nabla_{\mathbf{p}_f}A)^T+A\nabla_{\mathbf{p}_f}(\mathbf{L}\times\mathbf{a})
                                                         + \mathbf{a}(\nabla_{\mathbf{p}_f}B)^T+B\nabla_{\mathbf{p}_f}\mathbf{a}.
\end{equation}
The explicit gradients and derivatives of the Kepler invariants are given in Appendix~\ref{appendix} and take only $\mathcal{O}(1)$ operations to evaluate.

For the post-pulse action, all trajectories reaching the same $\mathbf{p}_{\mathrm{target}}$ have the same asymptotic energy $E=\mathbf{p}_{\mathrm{target}}^2/2$, so the energy integral $\int_{t_f}^{\infty}E\,dt$ contributes only an overall phase at fixed $t_f$ and can be dropped. Regularizing the logarithmic divergence of $\int_{t_f}^{\infty}(Z/r)\,dt$ along the outgoing Kepler hyperbola~\cite{PhysRevA.94.013415} gives the closed-form Coulomb phase
\begin{equation}
    \Phi_f = -\sqrt{aZ}\left[\ln e+\operatorname{arcsinh}\!\left(\frac{\mathbf{r}_f\cdot\mathbf{p}_f}{e\sqrt{aZ}}\right)\right],
\end{equation}
where $a=Z/(2E)$ and $e=\sqrt{1+2EL^2/Z^2}$ is the eccentricity, likewise retaining the explicit $Z$ scaling for arbitrary $Z>0$.

For short-range model potentials $V(\mathbf{r})=-Z/r+\delta V(r)$, we continue numerical ODE integration past $t_f$ until the outgoing electron reaches a matching radius $r_m$ at time $t_m$ where $\delta V(r_m)$ is negligible, and include the energy phase offset $E(t_m-t_f)$ in the action. Writing the pure-Coulomb Hamiltonian vector field for $\mathbf{z}=(\mathbf{r}^T,\mathbf{p}^T)^T$ as $\mathbf{X}_C(\mathbf{z})=(\mathbf{p}^T,-Z\mathbf{r}^T/r^3)^T$ and setting $\mathbf{K}_z=(\mathbf{K}_r,\mathbf{K}_p)$, conservation of $\mathbf{K}(\mathbf{z})$ along a pure Coulomb orbit implies $\mathbf{K}_z\mathbf{X}_C(\mathbf{z})=\mathbf{0}$. A trajectory-dependent matching time $t_m(\mathbf{p}_0)$ therefore adds no boundary term in a strictly Coulombic region:
\begin{equation}
\frac{d\mathbf{K}}{d\mathbf{p}_0}
=\mathbf{K}_z\left[\left.\frac{\partial\mathbf{z}}{\partial\mathbf{p}_0}\right|_{t=t_m}
+\mathbf{X}_C(\mathbf{z}_m)(\nabla_{\mathbf{p}_0}t_m)^T\right]
=\mathbf{K}_z\left.\frac{\partial\mathbf{z}}{\partial\mathbf{p}_0}\right|_{t=t_m}.
\label{eq:matching_invariance}
\end{equation}
When matching at a finite radius $r_m$ for an exponentially decaying core potential, the omitted matching-time term is $-\mathbf{K}_p\nabla\delta V(\mathbf{r}_m)(\nabla_{\mathbf{p}_0}t_m)^T$, whose magnitude is controlled directly by $|\nabla\delta V(r_m)|$.

\subsection{Exact total Jacobian for Newton refinement \label{subsec:inverse}}
To obtain quadratic Newton convergence when solving $\mathbf{F}_b(\mathbf{p}_0)=\mathbf{0}$ in Eq.~\eqref{eq:inverse_problem_set}, we differentiate the forward map $\mathcal{M}_b = \mathbf{K}\circ\boldsymbol{\varphi}_{t_f,t_0}\circ\mathcal{I}_b$ in Eq.~\eqref{eq:composite_map} with respect to $\mathbf{p}_0$. Because changing $\mathbf{p}_0$ also changes $t_0(\mathbf{p}_0)$ and $\mathbf{r}_e(\mathbf{p}_0)$ through Eqs.~\eqref{saddle-equation} and \eqref{tunnel_exit}, the total Jacobian is given by the chain rule:
\begin{equation}
    \mathbf{D}=\frac{d\mathbf{p}_{\infty}}{d\mathbf{p}_0} = \left.\frac{\partial\mathbf{p}_{\infty}}{\partial\mathbf{p}_0}\right|_{t_0,\mathbf{r}_e}+\frac{\partial\mathbf{p}_{\infty}}{\partial\mathbf{r}_e}\frac{d\mathbf{r}_e}{d\mathbf{p}_0}+\frac{\partial\mathbf{p}_{\infty}}{\partial t_0}(\nabla_{\mathbf{p}_0}t_0)^T.
    \label{eq:total_derivative}
\end{equation}

All continuum derivatives in Eq.~\eqref{eq:total_derivative} follow from a single $6\times 6$ variational matrix integrated over $[t_0,t_f]$ (or $[t_0,t_m]$ for short-range potentials). Writing Hamilton's equations for $\mathbf{z}=(\mathbf{r}^T,\mathbf{p}^T)^T$ as
\begin{equation}
    \dot{\mathbf{z}}=\mathbf{X}(t,\mathbf{z}),\qquad
    \mathbf{X}(t,\mathbf{z})=
    \begin{pmatrix}\mathbf{p}+\mathbf{A}(t)\\-\nabla V(\mathbf{r})\end{pmatrix},
\end{equation}
the finite-time stability matrix at fixed endpoint times $(t_0,t_f)$,
\begin{equation}
    \mathbf{M}(t_f,t_0)
    =\frac{\partial(\mathbf{r}_f,\mathbf{p}_f)}{\partial(\mathbf{r}_e,\mathbf{p}_0)}
    =\begin{pmatrix}\mathbf{M}_{rr}&\mathbf{M}_{rp}\\
                    \mathbf{M}_{pr}&\mathbf{M}_{pp}\end{pmatrix},
    \label{eq:finite_transition}
\end{equation}
collects the fixed-exit sensitivity blocks $\mathbf{M}_{rp}=\mathbf{R}(t_f)$ and $\mathbf{M}_{pp}=\mathbf{P}(t_f)$ from Eq.~\eqref{eq:jacobi_matrix_R} together with the tunnel-exit blocks $\mathbf{M}_{rr}=\partial\mathbf{r}_f/\partial\mathbf{r}_e$ and $\mathbf{M}_{pr}=\partial\mathbf{p}_f/\partial\mathbf{r}_e$. It satisfies the linear variational ODE
\begin{equation}
    \dot{\mathbf{M}}(\tau,t_0)=
    \begin{pmatrix}\mathbf{0}&\mathbf{I}\\-\mathbf{H}_V(\tau)&\mathbf{0}\end{pmatrix}\mathbf{M}(\tau,t_0),
    \qquad \mathbf{M}(t_0,t_0)=\mathbf{I}_6.
\end{equation}
Because the equations of motion are Hamiltonian, the exact variational matrix is symplectic,
\begin{equation}
    \mathbf{M}^T\mathbf{J}_0\mathbf{M}=\mathbf{J}_0,
    \qquad \mathbf{J}_0=\begin{pmatrix}\mathbf{0}&\mathbf{I}\\-\mathbf{I}&\mathbf{0}\end{pmatrix},
    \label{eq:symplectic_check}
\end{equation}
so the residual $\|\mathbf{M}^T\mathbf{J}_0\mathbf{M}-\mathbf{J}_0\|$ provides a direct check on the accuracy of the variational integration.

Multiplying $\mathbf{M}(t_f,t_0)$ by the Kepler Jacobian matrices $\mathbf{K}_r$ and $\mathbf{K}_p$ gives both asymptotic $3\times 3$ derivative blocks at once:
\begin{align}
    \mathbf{B}_r&\equiv\frac{\partial\mathbf{p}_{\infty}}{\partial\mathbf{r}_e}=\mathbf{K}_r\mathbf{M}_{rr}+\mathbf{K}_p\mathbf{M}_{pr},\\
    \mathbf{B}_p&\equiv\left.\frac{\partial\mathbf{p}_{\infty}}{\partial\mathbf{p}_0}\right|_{t_0,\mathbf{r}_e}=\mathbf{K}_r\mathbf{M}_{rp}+\mathbf{K}_p\mathbf{M}_{pp},
    \label{eq:Bp}
\end{align}
where $J_{\infty}=\det\mathbf{B}_p$ is the VVG stability determinant entering Eq.~\eqref{semi_amp}. Differentiating the flow $\boldsymbol{\varphi}_{t_f,t_0}(\mathbf{z}_0)$ with respect to its initial time $t_0$ at fixed $(\mathbf{z}_0,t_f)$ further gives the standard variational identity
\begin{equation}
    \left.\frac{\partial\mathbf{z}_f}{\partial t_0}\right|_{\mathbf{z}_0,t_f}
    =-\mathbf{M}(t_f,t_0)\mathbf{X}(t_0,\mathbf{z}_0).
    \label{eq:start_time_flow}
\end{equation}
Left-multiplying Eq.~\eqref{eq:start_time_flow} by $(\mathbf{K}_r,\mathbf{K}_p)$ yields the release-time derivative algebraically, without extra trajectory propagations:
\begin{equation}
    \frac{\partial\mathbf{p}_{\infty}}{\partial t_0}
    =-\mathbf{B}_r[\mathbf{p}_0+\mathbf{A}(t_0)]
      +\mathbf{B}_p\nabla V(\mathbf{r}_e).
\end{equation}
Introducing the column vector $\mathbf{g}_0=\nabla_{\mathbf{p}_0}t_0$ and the tunnel-exit derivative $\mathbf{Q}_e=d\mathbf{r}_e/d\mathbf{p}_0$, we can write Eq.~\eqref{eq:total_derivative} compactly as
\begin{equation}
    \mathbf{D}={}\mathbf{B}_p\big[\mathbf{I}+\nabla V(\mathbf{r}_e)\mathbf{g}_0^T\big]
              +\mathbf{B}_r\big\{\mathbf{Q}_e-[\mathbf{p}_0+\mathbf{A}(t_0)]\mathbf{g}_0^T\big\}.
    \label{eq:total_compact}
\end{equation}

\begin{figure}[htbp]
    \centering
    \includegraphics[width=1.0\linewidth]{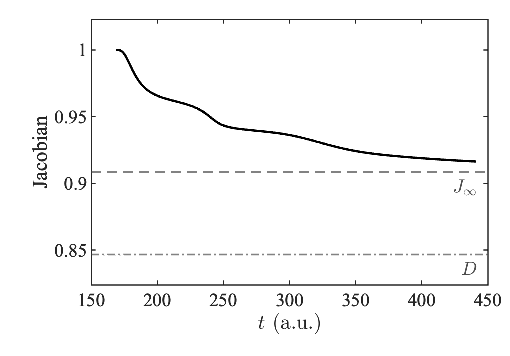}
    \caption{Comparison of the fixed-exit stability determinants and the total-Jacobian determinant for a single trajectory. The black solid curve shows the fixed-exit determinant $J(t)=\det[\partial\mathbf{p}(t)/\partial\mathbf{p}_0]$ during the laser pulse, starting from $J(t_0)=1$. The horizontal dashed line marks its asymptotic VVG value $J_{\infty}=\det\mathbf{B}_p=\det[\partial\mathbf{p}_{\infty}/\partial\mathbf{p}_0]$ from Eq.~\eqref{eq:asymptotic_jacobian}, and the horizontal dash-dotted line ($D$) marks the total-Jacobian determinant $\det\mathbf{D}=\det[d\mathbf{p}_{\infty}/d\mathbf{p}_0]$ from Eq.~\eqref{eq:total_compact}, which includes the dependence of $(t_0,\mathbf{r}_e)$ on $\mathbf{p}_0$.}
    \label{fig:jacobian}
\end{figure}

The sub-barrier derivatives $\mathbf{g}_0$ and $\mathbf{Q}_e$ follow by implicit differentiation of Eqs.~\eqref{saddle-equation} and \eqref{tunnel_exit}. Writing $\mathbf{v}_s=\mathbf{p}_0+\mathbf{A}(t_s)$, differentiating Eq.~\eqref{saddle-equation} gives
\begin{equation}
    \mathbf{g}_s\equiv\nabla_{\mathbf{p}_0}t_s
      =\frac{\mathbf{v}_s}{\mathbf{v}_s\cdot\mathbf{E}(t_s)},
    \qquad \mathbf{g}_0=\mathrm{Re}\,\mathbf{g}_s,
    \label{eq:saddle_derivative}
\end{equation}
where $\mathbf{v}_s\cdot\mathbf{E}(t_s)=\sum_{i=1}^3 v_{s,i}E_i(t_s)$ is taken without complex conjugation and $\mathbf{v}_s\cdot\mathbf{E}(t_s)\neq 0$ away from simple-saddle degeneracies. Applying the Leibniz rule to Eq.~\eqref{tunnel_exit} and noting that $\mathrm{Re}(t_0-t_s)\mathbf{I}=\mathbf{0}$ yields
\begin{equation}
    \mathbf{Q}_e=[\mathbf{p}_0+\mathbf{A}(t_0)]\mathbf{g}_0^T
      -\mathrm{Re}\big[\mathbf{v}_s\mathbf{g}_s^T\big],
    \label{eq:exit_derivative}
\end{equation}
so the bracket multiplying $\mathbf{B}_r$ in Eq.~\eqref{eq:total_compact} reduces to $-\mathrm{Re}[\mathbf{v}_s\mathbf{g}_s^T]$. Each Newton-Raphson step then solves the $3\times 3$ linear system
\begin{equation}
    \mathbf{D}\mathbf{h}=-\mathbf{F}_b(\mathbf{p}_0),
    \qquad
    \mathbf{p}_0\leftarrow\mathbf{p}_0+\mathbf{h}.
\end{equation}

Figure~\ref{fig:jacobian} illustrates the difference between these three determinants for a single trajectory. At the end of the pulse $t_f$, $J(t_f)$ has not yet converged to its asymptotic value $J_{\infty}$ because of post-pulse Coulomb focusing. At the same time, $J_{\infty}$ differs substantially from $\det\mathbf{D}$ because $(t_0,\mathbf{r}_e)$ vary with $\mathbf{p}_0$ along the saddle-point manifold. We show how this difference affects Newton convergence in Sec.~\ref{subsec:solver_results}.

\subsection{Symmetry-deflated continuation for out-of-plane orbits \label{subsec:deflation}}
When the laser electric field lies in the $xy$ polarization plane and the atomic potential is symmetric under $z\mapsto -z$, trajectories reaching the detection plane $p_{z,\mathrm{target}}=0$ include both planar orbits ($p_{z0}=0$) and symmetric pairs of out-of-plane orbits ($p_{z0}\neq 0$) pulled back to $p_z=0$ by Coulomb focusing. Splitting the initial momentum into in-plane components $\mathbf{u}=(p_{x0},p_{y0})$ and out-of-plane component $w=p_{z0}$, reflection symmetry implies (omitting the subscript $b$)
\begin{equation}
\mathbf{F}_\parallel(\mathbf{u},w)=\mathbf{F}_\parallel(\mathbf{u},-w),
\qquad F_z(\mathbf{u},w)=-F_z(\mathbf{u},-w)=w\mathcal{G}(\mathbf{u},w^2).
\end{equation}
Because planar solutions have $w=0$, standard Newton iterations started with a small out-of-plane offset $w\neq 0$ usually collapse back onto the planar root whenever $D_{zz}(\mathbf{u},0)\neq 0$.

To find out-of-plane roots without converging back to $w=0$, we divide out the trivial factor $w$ in the $z$ component and use the deflated residual and its analytical gradient:
\begin{align}
\widetilde{\mathbf{F}}(\mathbf{u},w)&=\big(F_x,F_y,F_z/w\big)^T,\qquad w\ne0,
\label{eq:deflated_residual}\\
\nabla_{\mathbf{p}_0}^T(F_z/w)&=\frac{\mathbf{D}_{z:}}{w}
-\frac{F_z}{w^2}\mathbf{e}_z^T,
\label{eq:deflated_jacobian}
\end{align}
where $\mathbf{D}_{z:}$ is the $z$ row of $\mathbf{D}$ and $\mathbf{e}_z=(0,0,1)^T$. For a smooth map, $\lim_{w\to 0}F_z(\mathbf{u},w)/w = \mathcal{G}(\mathbf{u},0)=D_{zz}(\mathbf{u},0)$, so any planar root with $D_{zz}(\mathbf{u},0)\neq 0$ has a nonzero deflated residual and is excluded from the roots of $\widetilde{\mathbf{F}}=\mathbf{0}$. Out-of-plane branches can split off from the planar family only where $D_{zz}(\mathbf{u},0)=0$. When the $2\times 2$ in-plane Jacobian block is invertible and $D_{zz}$ crosses zero smoothly as a control parameter $\mu$ (such as target momentum) passes through $\mu_c$, eliminating the in-plane variables locally gives the standard pitchfork expansion
\begin{equation}
 g(w,\mu)=w\big[\alpha(\mu-\mu_c)+\beta w^2+\cdots\big],\qquad\alpha\beta\ne0,
\end{equation}
and dividing by $w$ leaves the out-of-plane branch $\alpha(\mu-\mu_c)+\beta w^2+\cdots=0$. In practice, we generate initial guesses for $\widetilde{\mathbf{F}}=\mathbf{0}$ by adding a small offset in $w$ to converged planar roots, and then track recovered out-of-plane solutions across neighboring grid points by continuation. Every solution returned by the deflated solver is checked against the original residual criterion $\|\mathbf{F}\|_2<\varepsilon_F$ before being included in Eq.~\eqref{semi_amp}.

\subsection{Clustering, trust-region refinement, and deduplication \label{subsec:algorithm}}
As shown in Fig.~\ref{scheme} and Algorithm~\ref{alg:kite}, KITE combines forward trajectory clustering with local root refinement. First, we sample initial momenta across the allowed saddle branches, map each unbound trajectory to $\mathbf{p}_{\infty}$ via Eq.~\eqref{kepler}, and sort the trajectories into final-momentum bins. Within each bin, we group the initial conditions in $(\mathbf{p}_0,\mathrm{Re}\,t_s)$ space using density-based spatial clustering of applications with noise (DBSCAN)~\cite{Ester1996} with radius $\varepsilon_{\mathrm{DB}}$ and minimum cluster size $\mathrm{MinPts}$. Because defocusing makes rescattered trajectories orders of magnitude sparser than direct trajectories under uniform initial-momentum sampling~\cite{PhysRevA.108.033114}, taking the medoid of each cluster provides a representative initial guess without discarding sparse rescattering families; isolated DBSCAN noise points are also kept as extra guesses so that weakly populated branches are not missed.

\begin{figure}[htbp]
    \centering
    \includegraphics[width=1.0\linewidth]{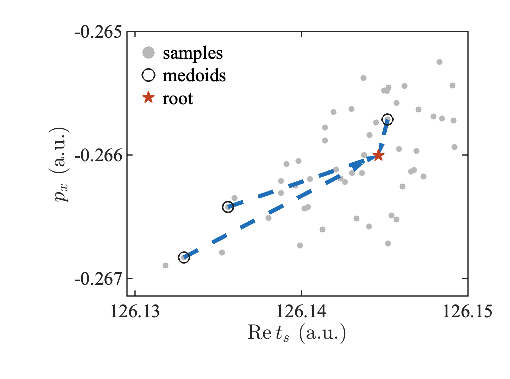}
    \caption{DBSCAN initial-guess selection and Newton refinement in a single target momentum bin. Gray dots show the $(\mathrm{Re}\,t_s,p_{x0})$ projection of forward-sampled trajectories falling inside the bin, and open black circles mark the medoids of three clusters. Blue dashed arrows show all three medoids converging to the same root (red star), illustrating why deduplication after refinement is needed to avoid double counting.}
    \label{fig:dbscan}
\end{figure}

Next, each initial guess is refined toward $\mathbf{p}_{\mathrm{target}}$ using the exact total Jacobian $\mathbf{D}$. When a guess lies close enough to a regular root, pure Newton steps $\mathbf{D}\mathbf{h}=-\mathbf{F}$ converge in two to four iterations. Near caustics or along steep rescattering branches, however, an unrestricted Newton step can overshoot the root. Whenever a full Newton step fails to reduce the residual norm sufficiently, KITE switches to Powell's trust-region dogleg method for the least-squares objective $\phi(\mathbf{p}_0)=\frac{1}{2}\|\mathbf{F}(\mathbf{p}_0)\|_2^2$, interpolating between the Cauchy steepest-descent step along $-\mathbf{D}^T\mathbf{F}$ and the Newton step $-\mathbf{D}^{-1}\mathbf{F}$ while adjusting the trust radius $\Delta$ (initialized at $\Delta_0=0.01$~a.u.) from the ratio $\rho=[\phi(\mathbf{p}_0)-\phi(\mathbf{p}_0+\mathbf{h})]/\Delta\phi_{\mathrm{pred}}$ of actual to predicted reduction in $\phi$ ($\rho=0$ if $\Delta\phi_{\mathrm{pred}}\le 0$). Specifically, $\Delta$ is reduced to $0.25\Delta$ when $\rho<0.25$, increased to $\min(2\Delta,1.0)$~a.u.\ when $\rho>0.75$ and the dogleg step lies on the trust-region boundary ($\|\mathbf{h}\|_2=\Delta$), and kept unchanged otherwise. Refinement terminates once $\|\mathbf{F}\|_2<\varepsilon_F$, when the step norm drops below double-precision machine epsilon, or after $200$ iterations.

The DBSCAN parameters affect only how initial guesses are chosen; whether a refined trajectory is accepted as a root is decided solely by the residual tolerance $\|\mathbf{F}\|_2<\varepsilon_F$. Because finite bin widths or small clustering radii can split a single basin of attraction into several clusters that converge to the same trajectory, we deduplicate all converged roots at each $\mathbf{p}_{\mathrm{target}}$ by comparing both $\mathbf{p}_0$ and $t_s$. This keeps distinct ionization times separate while removing duplicate copies of the same orbit. Forward sampling determines which attraction basins are visited, whereas the residual check $\|\mathbf{F}\|_2<\varepsilon_F$ guarantees that every retained trajectory satisfies the boundary condition accurately.

Figure~\ref{fig:dbscan} shows an example of clustering and deduplication for the momentum bin centered at $\mathbf{p}_{\mathrm{target}}=(0.501,0,-2.000)$~a.u. In this bin, $1{,}352$ forward trajectories are grouped by DBSCAN ($\varepsilon_{\mathrm{DB}}=0.002$, $\mathrm{MinPts}=2$) into $19$ cluster medoids plus $7$ retained noise points. Refining these $26$ initial guesses produces $23$ converged solutions with $\|\mathbf{F}\|_2<10^{-10}$~a.u. and $3$ unconverged runs above tolerance, which are discarded. Removing duplicates satisfying $\sqrt{|\Delta \mathbf{p}_0|^2+ |\Delta t_s|^2}< 10^{-2}$ merges $6$ repeated solutions---including the three medoids shown in Fig.~\ref{fig:dbscan}---leaving $17$ distinct interfering trajectories at this grid point.

For the PMD calculations in Sec.~\ref{sec: results}, the final-momentum grids and forward-sampling histogram bins both use a uniform spacing $\Delta p=0.005$~a.u. along each active coordinate: $401\times 1201$, $401\times 1401$, and $321\times 901$ grid points on $[0.001,p_{x,\max}]\times[p_{z,\min},p_{z,\max}]$ for linearly polarized hydrogen, argon, and helium, respectively, and $801\times 801$ and $1001\times 1001$ points on $[p_{x,\min},p_{x,\max}]\times[p_{y,\min},p_{y,\max}]$ in the polarization plane for circularly polarized hydrogen and bicircular helium. In the linearly polarized runs (Figs.~\ref{fig:Hcompare} and \ref{fig:comparison}), forward sampling launches $3\times 10^8(2n_p+2)$ trajectories for an $n_p$-cycle pulse, divided equally among three uniform random regions in $(p_{x0},p_{z0})$: $[-0.7,p_{x,\max}+0.1]\times[p_{z,\min}-0.5,p_{z,\max}+0.5]$, $[-0.5,0.5]\times[-1.0,1.0]$, and $[-0.1,0.1]\times[-0.3,0.3]$~a.u. Because trajectory weights in Eq.~\eqref{semi_amp} are determined by $\mathcal{W}_s/\sqrt{|J_{\infty,s}|}$ at the deduplicated roots rather than by bin counts, KITE decouples the physical amplitude from the forward-sampling density and can oversample small-$|\mathbf{p}_0|$ rescattering regions without biasing the PMD. For the polarization-plane runs in Fig.~\ref{fig:attoclockandw2w}, $(p_{x0},p_{y0})$ is sampled uniformly over $[p_{x,\min}-0.5,p_{x,\max}+0.5]\times[p_{y,\min}-0.5,p_{y,\max}+0.5]$~a.u., launching $10^8(n_p+1)$ trajectories for circularly polarized hydrogen and $10^8(3n_p+2)$ trajectories for bicircular helium. Table~\ref{tab:parameters} lists the numerical settings used in our benchmark and full-PMD calculations.

\begin{table}[tbp]
\centering
\caption{Numerical settings used in the KITE benchmark and full-PMD calculations. All momenta, lengths, times, and tolerances are in atomic units.}
\label{tab:parameters}
\small
\begin{tabularx}{\linewidth}{@{}lX@{}}
\toprule
Parameter & Numerical setting \\
\midrule
ODE integrator & Adaptive Dormand-Prince RK45 integrating the trajectory and $6\times 6$ variational matrix together \\
ODE error tolerances & Absolute and relative trajectory tolerances $10^{-12}$ (all calculations) \\
Asymptotic matching radius $r_m$ & $60$ for linearly polarized He (Fig.~\ref{fig:comparison}); $75$ for Ar (Fig.~\ref{fig:comparison}) and bicircular He (Fig.~\ref{fig:attoclockandw2w}) \\
Residual tolerance $\varepsilon_F$ & $10^{-12}$ in Fig.~\ref{fig:jacobian_dogleg}; $10^{-10}$ in all full-PMD calculations, Table~\ref{tab:convergence_stat}, and Fig.~\ref{fig:dbscan} \\
Maximum solver iterations & $200$; step stagnation below machine epsilon \\
Momentum-grid spacing $\Delta p$ & $0.005$ along each active coordinate (equal forward bin width) \\
Forward trajectory count & $3\times 10^8(2n_p+2)$ in Figs.~\ref{fig:Hcompare} and \ref{fig:comparison}; $10^8(n_p+1)$ (H) and $10^8(3n_p+2)$ (He) in Fig.~\ref{fig:attoclockandw2w} \\
Local bin sample count & $1{,}352$ forward trajectories (Fig.~\ref{fig:dbscan}) \\
DBSCAN parameters & $\varepsilon_{\mathrm{DB}}=0.002$, $\mathrm{MinPts}=2$ (Fig.~\ref{fig:dbscan} and Ar in Fig.~\ref{fig:comparison}); $\varepsilon_{\mathrm{DB}}=0.005$, $\mathrm{MinPts}=2$ (all other PMDs); $(\mathbf{p}_0,\mathrm{Re}\,t_s)$ metric, noise retained \\
Deduplication threshold & $\sqrt{|\Delta \mathbf{p}_0|^2+ |\Delta t_s|^2}< 10^{-2}$ (all calculations) \\
Trust-region radius & $\Delta_0=0.01$, $\Delta_{\max}=1.0$ ($\Delta\leftarrow 0.25\Delta$ for $\rho<0.25$; $\Delta\leftarrow\min(2\Delta,1.0)$ on boundary for $\rho>0.75$) \\
\bottomrule
\end{tabularx}
\end{table}

\begin{algorithm}[tbp]
\caption{Kepler-assisted inverse trajectory enumeration (KITE)}
\label{alg:kite}
\begin{algorithmic}[1]
\Require Target momentum grid $\{\mathbf{p}_{\mathrm{target}}\}$, initial-momentum sampling domain, tolerances $(\varepsilon_F, \varepsilon_{\mathrm{DB}}, \mathrm{MinPts})$
\Ensure Semiclassical ionization amplitudes $M(\mathbf{p}_{\mathrm{target}})$ on the momentum grid
\State Sample initial momenta $\mathbf{p}_0$ and solve Eq.~\eqref{saddle-equation} for physical saddle times $t_s$
\State Propagate trajectories to $t_f$ (or matching time $t_m$), evaluate $\mathbf{p}_{\infty}$ via Eq.~\eqref{kepler}, and sort into momentum bins
\For{each grid point $\mathbf{p}_{\mathrm{target}}$}
  \State Cluster bin samples with DBSCAN and collect cluster medoids and retained noise points as initial guesses
  \For{each initial guess}
    \State Compute $t_s$, real tunnel exit $\mathbf{r}_e$, continuum trajectory, and $6\times 6$ variational matrix $\mathbf{M}$
    \State Evaluate $\mathbf{B}_r,\mathbf{B}_p$ via Eq.~\eqref{eq:Bp}, residual $\mathbf{F}$, and total Jacobian $\mathbf{D}$ via Eq.~\eqref{eq:total_compact}
    \State Run Newton-dogleg iterations until $\|\mathbf{F}\|_2<\varepsilon_F$ or a stopping limit is reached
    \If{$\|\mathbf{F}\|_2<\varepsilon_F$}
      \State Check $(\mathbf{p}_0,t_s)$ against stored roots and keep if distinct
    \Else
      \State Discard unconverged candidate and record stopping status
    \EndIf
  \EndFor
  \If{system is reflection-symmetric and $p_{z,\mathrm{target}}=0$}
    \State Offset converged planar roots in $p_{z0}$ to initialize deflated solves $\widetilde{\mathbf{F}}=\mathbf{0}$ [Eq.~\eqref{eq:deflated_residual}]
    \State Keep off-plane solutions with $\|\mathbf{F}\|_2<\varepsilon_F$ and remove duplicates
  \EndIf
  \State Compute $J_{\infty}=\det\mathbf{B}_p$, regularized actions, and Maslov indices $\nu_s$, and sum Eq.~\eqref{semi_amp}
\EndFor
\end{algorithmic}
\end{algorithm}

\section{Results and discussion \label{sec: results}}
\subsection{Solver convergence, analytical Kepler matching, and trust-region stabilization \label{subsec:solver_results}}
For the linearly polarized tests below, we use pulses with a $\sin^2$ vector-potential envelope polarized along $\hat{\mathbf{e}}_z$,
\begin{equation}
    \mathbf{A}(t)=A_0\sin(\omega t)\sin^2\!\left(\frac{\pi t}{t_f}\right)\hat{\mathbf{e}}_z,
    \qquad 0<t<t_f,
\end{equation}
and $\mathbf{A}(t)=\mathbf{0}$ outside $[0,t_f]$, where $A_0$ is the vector-potential amplitude, $\omega$ is the carrier frequency, and $t_f=2\pi n_p/\omega$ is the duration of an $n_p$-cycle pulse.

\begin{figure}[tbp]
\centering
\includegraphics[width=\linewidth]{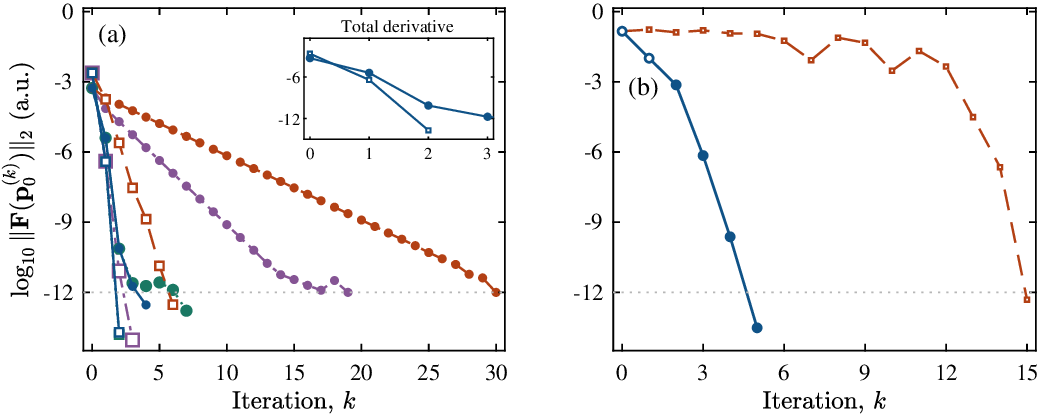}
\caption{Convergence of root refinement for hydrogen in a two-cycle linearly polarized pulse at $\mathbf{p}_{\mathrm{target}}=(0.321,0,1.100)$~a.u. (a) Residual norm versus Newton iteration using the analytical total Jacobian $\mathbf{D}$ (blue solid), the fixed-exit matrix $\mathbf{B}_p$ (orange dashed), and central finite differences of the full map with step sizes $h=10^{-5}$~a.u. (green dotted) and $h=10^{-2}$~a.u. (purple dash-dotted). Open squares and filled circles denote direct and rescattering orbits, respectively; the inset zooms in on the early total-Jacobian iterations. (b) Pure Newton (orange dashed squares) versus trust-region dogleg steps (blue solid circles) started from the same displaced initial guess on the rescattering branch using the analytical total Jacobian $\mathbf{D}$ (initial trust radius $0.01$~a.u.; filled blue circles mark accepted full Newton steps after the first trust-region step). Horizontal dotted lines mark the residual tolerance $\varepsilon_F=10^{-12}$~a.u.}
\label{fig:jacobian_dogleg}
\end{figure}

Figure~\ref{fig:jacobian_dogleg} tests the effect of the Jacobian and trust-region step control on one direct orbit and one rescattering orbit of hydrogen ($I_p=0.5$~a.u., $Z=1$) reaching the same final momentum $\mathbf{p}_{\mathrm{target}}=(0.321,0,1.100)$~a.u. in a two-cycle pulse ($\omega=0.057$~a.u., $A_0=1.3243$~a.u., $n_p=2$). The active variables are $(p_{x0},p_{z0})$ with $p_{y0}=0$. At each evaluation, we recompute $t_s$ and $\mathbf{r}_e$ on the chosen saddle branch, integrate the trajectory and variational equations together using adaptive RK45 with $10^{-12}$ absolute and relative tolerances, and evaluate the asymptotic state via the Kepler map. All methods start from the same initial guess.

In Fig.~\ref{fig:jacobian_dogleg}(a), Newton iterations using the analytical total Jacobian $\mathbf{D}$ drop below $\|\mathbf{F}\|_2 = 10^{-12}$~a.u. in $2$ steps for the direct orbit and $4$ steps for the rescattering orbit. Along the direct orbit, the residual decreases quadratically from $2.38\times10^{-3}$ to $3.89\times10^{-7}$ and $1.96\times10^{-14}$~a.u. Replacing $\mathbf{D}$ with the fixed-exit matrix $\mathbf{B}_p$ spoils quadratic convergence: the error decreases only linearly, requiring $6$ iterations for the direct orbit and $30$ for the rescattering orbit. Central finite differences of the full map recover fast convergence ($2$ and $7$ steps for $h=10^{-5}$~a.u., compared with $3$ and $19$ steps when finite-difference error grows at $h=10^{-2}$~a.u.), but each step requires four extra trajectory propagations in two dimensions (six in three dimensions). Counting all forward propagations including the initial evaluation, converging the rescattering orbit takes $36$ trajectory evaluations for $h=10^{-5}$~a.u. and $96$ for $h=10^{-2}$~a.u., versus only $5$ with the analytical total Jacobian.

Figure~\ref{fig:jacobian_dogleg}(b) compares pure Newton and dogleg steps starting from an initial guess displaced by $0.016$~a.u. from the rescattering root, outside the immediate region of quadratic convergence. Because the momentum map varies steeply near rescattering, the first unrestricted Newton step has length $0.1023$~a.u. and overshoots, leading to nonmonotonic residuals that take $15$ steps to converge. With dogleg step control, the first step is limited to the initial trust radius of $0.01$~a.u., bringing the iterate into the local quadratic basin so that four subsequent full Newton steps reach $10^{-12}$~a.u. in $5$ iterations total.

\begin{figure}[tbp]
\centering
\includegraphics[width=\linewidth]{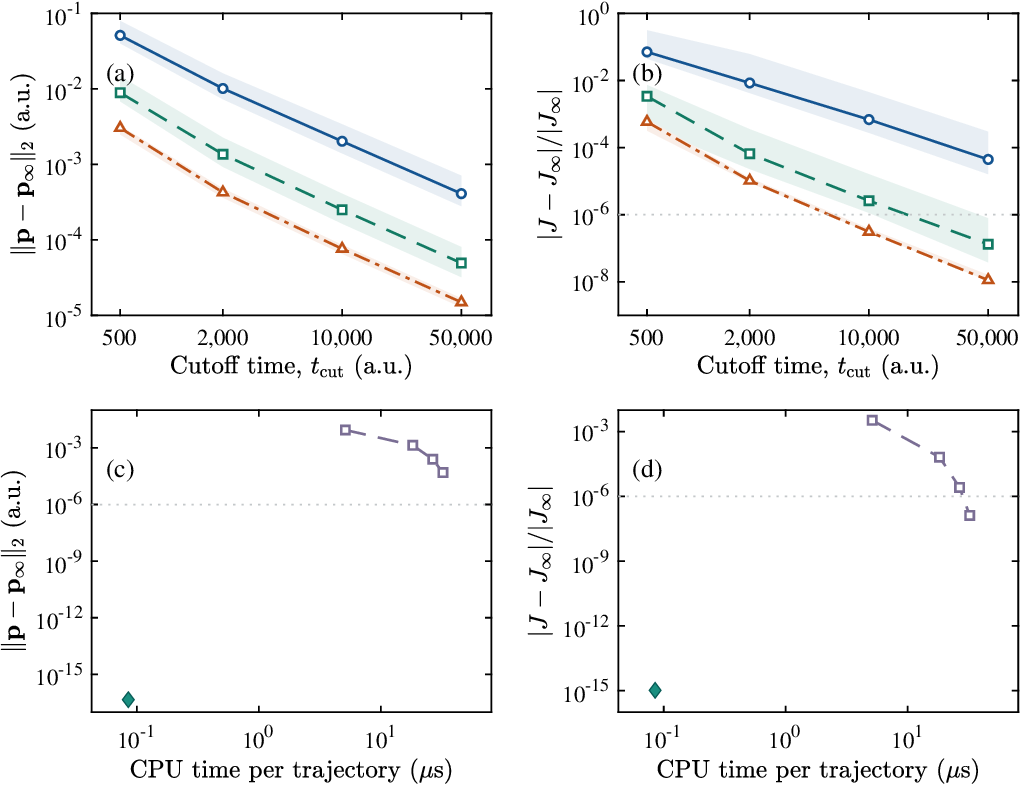}
\caption{Accuracy and single-thread CPU time of post-pulse Coulomb matching for $24$ escaping hydrogen trajectories in a four-cycle pulse ending at $t_f=440.9253$~a.u. (a,b) Momentum error and relative stability-determinant error of numerical RK45 integration as functions of the cutoff time $t_{\mathrm{cut}}$ measured from the start of the pulse. Blue circles, green squares, and orange triangles correspond to three energy groups of eight trajectories each with $0<E\leq0.05$, $0.05<E\leq0.5$, and $E>0.5$~hartree; curves show group medians and shaded bands show interquartile ranges. (c,d) Overall median errors across all $24$ trajectories versus median single-thread CPU time per trajectory for RK45 (purple dashed squares) and analytical Kepler matching at $t_f$ (green diamond). Successive RK45 points correspond to $t_{\mathrm{cut}}=500$, $2000$, $10^4$, and $5\times10^4$~a.u. Errors are measured against an independent 75-digit hyperbolic Kepler solution; horizontal dotted lines in (b)-(d) mark $10^{-6}$.}
\label{fig:kepler_tail}
\end{figure}

Figure~\ref{fig:kepler_tail} compares the accuracy and CPU cost of analytical Kepler matching against direct numerical integration in the Coulomb tail. Starting from the same double-precision phase-space states and $3\times 3$ fixed-exit sensitivity matrices $(\mathbf{R}_f,\mathbf{P}_f)$ at the end of a four-cycle hydrogen pulse ($t_f=440.9253$~a.u., other laser parameters as in Fig.~\ref{fig:jacobian_dogleg}), we test $24$ escaping trajectories divided evenly into three energy intervals spanning $0.00368 \le E \le 0.908$~hartree. The RK45 integration uses $10^{-12}$ absolute and relative tolerances. Errors are evaluated against an independent 75-digit hyperbolic Kepler calculation.

Even at $t_{\mathrm{cut}}=5\times10^4$~a.u., numerical tail integration still leaves overall median errors of $4.93\times10^{-5}$~a.u. in $\mathbf{p}_{\infty}$ and $1.32\times10^{-7}$ in $J_{\infty}=\det\mathbf{B}_p$. For the lowest-energy group ($0<E\leq 0.05$~hartree), the median momentum error increases to $4.10\times10^{-4}$~a.u. and the median relative error in $J_{\infty}$ increases to $4.44\times10^{-5}$. The larger momentum error at low energy is consistent with the leading Coulomb-tail correction, $|\mathbf{p}_{\infty}-\mathbf{p}(t_{\mathrm{cut}})|\sim Z/(2Et_{\mathrm{cut}})$. Analytical Kepler matching at $t_f$ removes this cutoff error entirely, giving overall median errors of $4.55\times10^{-17}$~a.u. in $\mathbf{p}_{\infty}$ and $1.02\times10^{-15}$ in $J_{\infty}$.

Figures~\ref{fig:kepler_tail}(c) and \ref{fig:kepler_tail}(d) show that analytical Kepler matching takes a median CPU time of $0.0850\,\mu\mathrm{s}$ per trajectory, compared with $32.3\,\mu\mathrm{s}$ for RK45 integrated to $t_{\mathrm{cut}}=5\times10^4$~a.u. This reduces the post-pulse evaluation cost by a factor of about $380$ relative to RK45 while reaching machine precision. Timings were measured in double precision on an Apple M1 Pro processor (Apple Clang 21), excluding in-pulse propagation and file I/O, using five runs after warm-up for RK45 and nine batches of $12{,}000$ evaluations per trajectory after warm-up for the Kepler map.

\begin{table}[tbp]
\centering
\caption{Root-refinement statistics for the full two-cycle hydrogen PMD before deduplication ($17{,}394{,}949$ refinement runs in total; deduplication retains $9{,}241{,}955$ distinct trajectories across the $401\times 1201$ momentum grid). Only the Newton-converged and dogleg-converged runs satisfy the residual tolerance $\|\mathbf{F}\|_2 < \varepsilon_F = 10^{-10}$~a.u. The last three columns report the mean and median iteration counts for converged runs and the mean final residual $\|\mathbf{F}\|_2$ for unconverged runs (which are discarded).}
\label{tab:convergence_stat}
\small
\begin{tabular}{@{}lrrrrr@{}}
\toprule
Outcome & Runs & Share (\%) & Mean iter. & Median iter. & Mean $\|\mathbf{F}\|_2$ (a.u.) \\
\midrule
Newton converged & 16,709,030 & 96.0568 & 3.34 & 2 & --- \\
Dogleg converged & 184,783 & 1.0623 & 53.05 & 40 & --- \\
\textbf{Converged ($\|\mathbf{F}\|_2<\varepsilon_F$)} & \textbf{16,893,813} & \textbf{97.1191} & --- & --- & --- \\
\midrule
Step-size stagnation & 467,312 & 2.6865 & --- & --- & $7.61\times10^{-4}$ \\
Iteration limit reached & 33,824 & 0.1944 & --- & --- & $6.97\times10^{-4}$ \\
\bottomrule
\end{tabular}
\end{table}

Table~\ref{tab:convergence_stat} summarizes the refinement outcomes across all $17{,}394{,}949$ initial guesses (before deduplication) in the full two-cycle hydrogen PMD calculation. Pure Newton steps converge $96.06\%$ of all runs below $\varepsilon_F=10^{-10}$~a.u. with a median of $2$ iterations (mean $3.34$), and trust-region dogleg steps converge another $184{,}783$ sensitive rescattering runs, bringing the total number of converged runs to $16{,}893{,}813$ ($97.12\%$). Applying the deduplication criterion $\sqrt{|\Delta \mathbf{p}_0|^2+ |\Delta t_s|^2}< 10^{-2}$ at each grid point merges repeated solutions from split attraction basins and leaves $9{,}241{,}955$ distinct interfering trajectories across the $401\times 1201$ momentum grid.

The remaining $2.88\%$ of runs stop above the residual tolerance and fall into two categories: $467{,}312$ cases of step-size stagnation (mean and median final residuals of $7.61\times10^{-4}$ and $4.22\times10^{-4}$~a.u.) and $33{,}824$ cases that reach the $200$-iteration limit (mean and median residuals of $6.97\times10^{-4}$ and $5.54\times10^{-4}$~a.u.). For the least-squares objective $\phi=\frac{1}{2}\|\mathbf{F}\|_2^2$, a stationary point $\nabla\phi=\mathbf{D}^T\mathbf{F}=\mathbf{0}$ with nonzero $\mathbf{F}$ can occur when $\mathbf{p}_{\mathrm{target}}$ lies on the dark side of a caustic where $\mathbf{D}$ becomes singular; however, step-size stagnation by itself neither confirms a caustic nor rules out a root farther away. Algorithm~\ref{alg:kite} therefore uses $\|\mathbf{F}\|_2<\varepsilon_F$ directly as the acceptance criterion regardless of the stopping reason, and all above-tolerance runs are excluded from the PMDs.

\subsection{Comparisons with TDSE in Coulomb and short-range model potentials}
We benchmark the KITE PMDs against three-dimensional numerical solutions of Eq.~\eqref{TDSE} computed with the \textsc{QPC-TDSE} code~\cite{ZHANG2023108787}. The wavefunction is expanded in ninth-order B-splines and spherical harmonics,
\begin{equation}
    \Psi(\mathbf{r}, t) = \frac{1}{r}\sum_{nlm}c_{nlm}(t)B_n(r)Y_l^m(\theta,\phi),
\end{equation}
and propagated using a Crank-Nicolson scheme with split-operator laser coupling. The initial bound state is obtained by diagonalizing the field-free Hamiltonian $H_0$ for each atomic potential; for linear polarization along $\hat{\mathbf{e}}_z$, cylindrical symmetry fixes $m=0$. At the end of the pulse $t=t_f$, the ionization amplitude is extracted by projecting onto the exact incoming scattering states of the same potential,
\begin{equation}
    M(\mathbf{p}) = \langle\psi_{\mathbf{p}}^{(-)}|\Psi(\mathbf{r},t_f)\rangle,
\end{equation}
which accounts for the asymptotic potential exactly without requiring post-pulse wave-packet propagation in a large box.

\begin{figure}[!htbp]
    \centering
    \includegraphics[width=\linewidth,height=0.78\textheight,keepaspectratio]{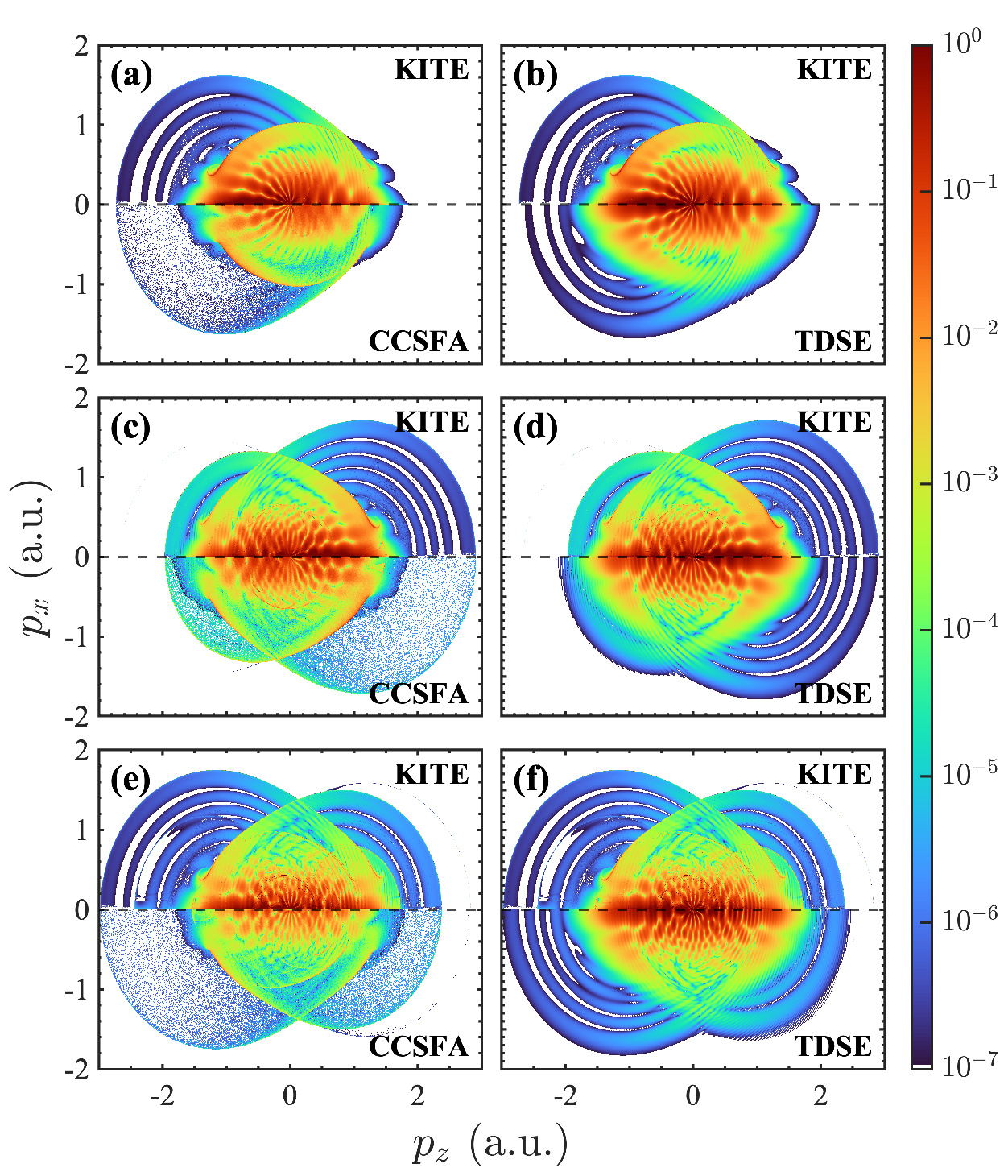}
    \caption{Hydrogen PMDs in linearly polarized $800$-nm pulses with peak intensity $2\times10^{14}~\mathrm{W/cm^2}$ ($A_0=1.3243$~a.u.) and durations of (a,b) two, (c,d) three, and (e,f) four optical cycles. In each panel, the upper half shows the KITE result, while the lower half shows forward-binned CCSFA (left column) and three-dimensional TDSE results (right column) on a seven-decade logarithmic color scale, up to a single overall normalization factor.}
    \label{fig:Hcompare}
\end{figure}

Atomic hydrogen ($V(r)=-1/r$) provides a direct baseline test because the Kepler map is exact immediately at $t_f$. Figure~\ref{fig:Hcompare} compares KITE, forward-binned CCSFA, and TDSE PMDs for two-, three-, and four-cycle $800$-nm pulses at $2\times10^{14}~\mathrm{W/cm^2}$ ($A_0=1.3243$~a.u.). Each forward CCSFA distribution is obtained by launching $10^8(2n_p+2)$ trajectories uniformly over a rectangular initial-condition box. In the TDSE calculations, we use a radial box $r_{\max}\simeq 2.24A_0t_f$ with roughly $2r_{\max}$ uniformly spaced B-splines, $l_{\max}\simeq(I_p+2.5A_0^2)/\omega$, and time step $\Delta t = 0.008$~a.u., all checked for convergence.

Comparing the left and right columns of Fig.~\ref{fig:Hcompare} shows the sampling limitation of forward binning: even with $6\times 10^8$ to $10^9$ trajectories, uniform forward sampling resolves the bright low-energy region but leaves the outer high-order above-threshold ionization (HATI) rescattering rings noisy and underpopulated~\cite{PhysRevA.108.033114} (matching KITE's $3\times$ larger forward ensemble in uniform binning would reduce statistical bin noise by only $\sqrt{3}$, whereas unweighted nested boxes cannot be superposed directly in histogram binning without distorting relative trajectory weights). By clustering sparse forward samples in initial-condition space and refining each branch onto the momentum grid with its VVG weight and Maslov phase, KITE recovers both the low-energy holographic fringes and the outer HATI rings over several orders of magnitude, in good agreement with the TDSE including the interference minima along the polarization axis. Remaining differences appear mainly near the direct-ionization cutoff $E=2U_p$ ($U_p=A_0^2/4$), where sub-barrier Coulomb effects neglected in Eq.~\eqref{saddle-equation} and caustics in the standard VVG prefactor play a role~\cite{PhysRevLett.117.243003}.

\begin{figure}[!htbp]
    \centering
    \includegraphics[width=\linewidth,height=0.75\textheight,keepaspectratio]{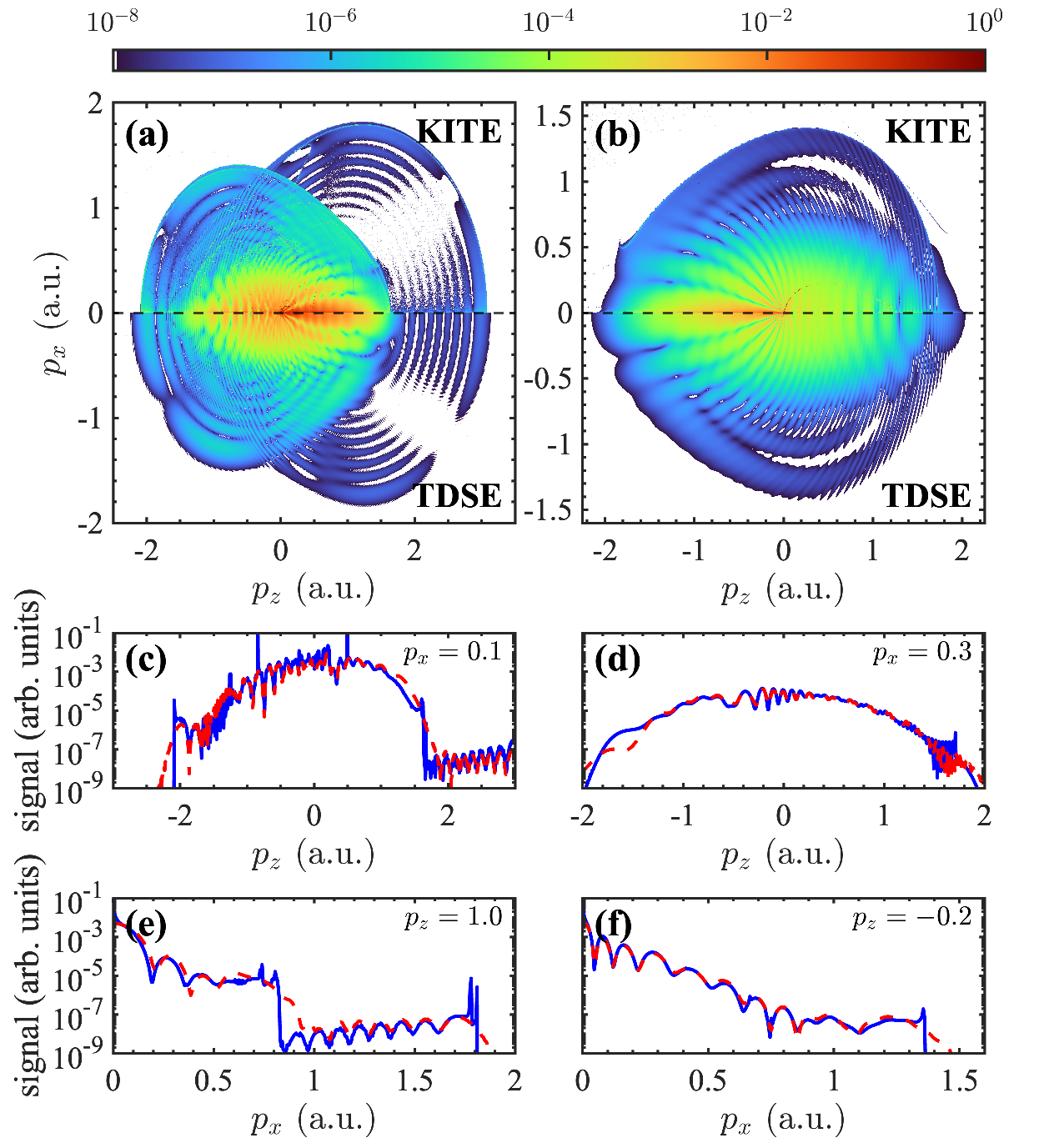}
    \caption{Benchmarks for short-range atomic model potentials: Ar with the Tong-Lin potential (left column; $\omega=0.038$~a.u., $A_0=1.4046$~a.u., $n_p=3$) and He with the Muller potential (right column; $\omega=0.057$~a.u., $A_0=1.8728$~a.u., $n_p=2$). (a,b) Two-dimensional PMDs from KITE (upper half) and TDSE (lower half) on a logarithmic color scale. (c,d) Longitudinal momentum cuts along $p_x=0.1$ and $0.3$~a.u., respectively. (e,f) Transverse momentum cuts along $p_z=1.0$ and $-0.2$~a.u., respectively. Each cut averages the PMD over a $\pm0.01$~a.u. window in the perpendicular momentum component; blue solid and red dashed curves show KITE and TDSE results, respectively, up to a single overall normalization factor per target.}
    \label{fig:comparison}
\end{figure}

Figure~\ref{fig:comparison} extends the test to rare-gas model potentials with short-range core screening: argon with the Tong-Lin potential~\cite{Tong_2005} ($\omega=0.038$~a.u., $A_0=1.4046$~a.u., $n_p=3$) and helium with the Muller potential~\cite{PhysRevA.60.1341} ($\omega=0.057$~a.u., $A_0=1.8728$~a.u., $n_p=2$). Here, Hamilton's equations and the $6\times 6$ variational matrix are integrated in the full model potential using its exact Hessian until the electron reaches the asymptotic $-Z/r$ region at $r_m=75$~a.u.\ for argon and $r_m=60$~a.u.\ for helium, where we match to the analytical Kepler map as described in Sec.~\ref{subsec:kepler} and include the energy phase offset for trajectory-dependent matching times $t_m$.

Both the PMDs and the longitudinal and transverse cuts in Figs.~\ref{fig:comparison}(c)-\ref{fig:comparison}(f) agree well with the TDSE benchmarks over several orders of magnitude. In particular, KITE reproduces the deep target-dependent diffraction minima along the backscattered HATI rings of argon~\cite{PhysRevLett.100.143002,PhysRevLett.100.013903}, which require both finding all contributing hard-rescattering branches and tracking their Maslov phase jumps accurately. For each target in Fig.~\ref{fig:comparison}, we apply the same momentum-independent normalization factor to the KITE PMD and its longitudinal and transverse cuts. Because KITE combines a continuum VVG propagator with an SFA tunneling prefactor and hydrogenlike initial orbitals, we use these comparisons to test the fringe positions, fringe contrast, and plateau slopes and leave the absolute ionization yield undetermined.

\subsection{Non-axisymmetric three-dimensional fields and out-of-plane trajectories}
When cylindrical symmetry is broken, the momentum map becomes fully three-dimensional and all magnetic sublevels $m$ couple in grid-based TDSE calculations. To test KITE in three-dimensional geometries, we consider hydrogen in a circularly polarized attoclock pulse and helium in a counterrotating bicircular $\omega$-$2\omega$ pulse. Both pulses lie in the $xy$ polarization plane with vector potential
\begin{equation}
    \mathbf{A}(t)=f(t)\Big\{A_1\big[\sin(\omega t)\hat{\mathbf{e}}_x+\sigma\cos(\omega t)\hat{\mathbf{e}}_y\big]+\,A_2\big[\sin(2\omega t)\hat{\mathbf{e}}_x-\sigma\cos(2\omega t)\hat{\mathbf{e}}_y\big]\Big\},
\end{equation}
where $f(t)=\sin^2(\pi t/t_f)$ for $0<t<t_f$, $t_f=4\pi/\omega$, and $\omega=0.057$~a.u. For circularly polarized H (pure Coulomb potential), $A_1=0.6621$~a.u., $A_2=0$, and $\sigma=1$; for bicircular He (Tong-Lin potential, matched to the Kepler map at $r_m=75$~a.u.), $A_1=1.3246$~a.u., $A_2=1.1417$~a.u., and $\sigma=-1$. The TDSE simulations retain all coupled magnetic quantum numbers $m=-l,\ldots,l$ up to $l_{\max}$.

\begin{figure}[htbp]
    \centering
    \includegraphics[width=\linewidth,height=0.65\textheight,keepaspectratio]{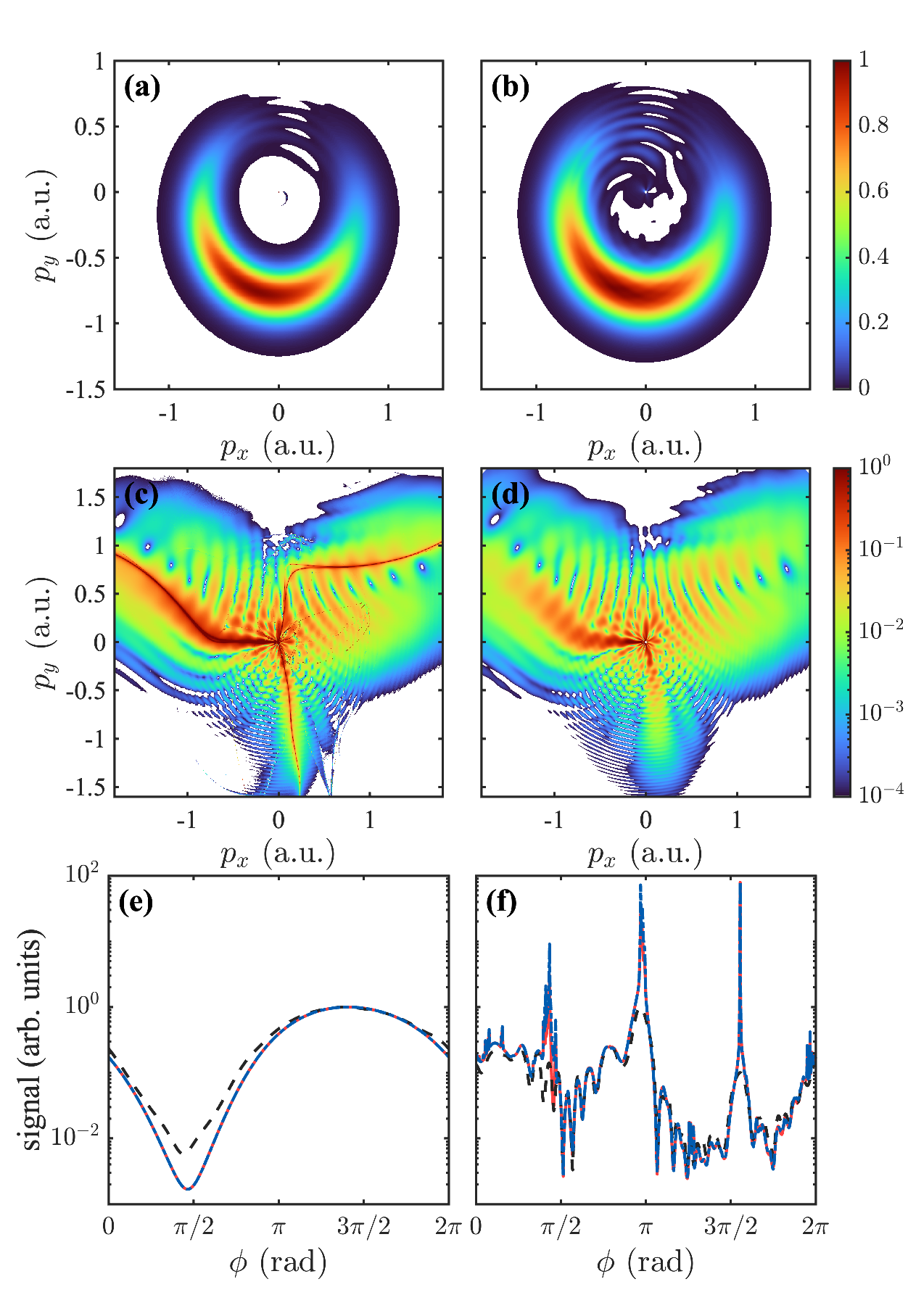}
    \caption{Three-dimensional benchmarks without cylindrical symmetry: (a,b) H in a circularly polarized pulse and (c,d) He in a counterrotating $\omega$-$2\omega$ bicircular pulse, comparing KITE (left) and TDSE (right) PMDs in the polarization plane $p_z=0$. (e,f) Azimuthal angular distributions radially averaged over $p=0.75\pm0.05$~a.u., with $p_x=p\cos\phi$ and $p_y=p\sin\phi$. Black dashed curves show TDSE results, red solid curves show KITE with planar orbits only ($p_{z0}=0$), and blue dash-dotted curves include out-of-plane saddle orbits ($p_{z0}\neq 0$) found by symmetry-deflated continuation. TDSE curves are normalized to their maxima, while the two KITE curves for each target share the same scaling factor.}
    \label{fig:attoclockandw2w}
\end{figure}

Figure~\ref{fig:attoclockandw2w} compares the PMDs in the polarization plane ($p_z=0$) and the angular distributions radially averaged over the narrow range $p=0.75\pm0.05$~a.u. Planar saddle orbits ($p_{z0}=0$) already capture the main emission pattern, reproducing both the Coulomb attoclock offset angle in H [Figs.~\ref{fig:attoclockandw2w}(a), \ref{fig:attoclockandw2w}(b), and \ref{fig:attoclockandw2w}(e)] and the three-fold symmetric lobes and interference fringes in bicircular He [Figs.~\ref{fig:attoclockandw2w}(c), \ref{fig:attoclockandw2w}(d), and \ref{fig:attoclockandw2w}(f)]. In addition, Coulomb focusing along $z$ pulls trajectories launched with nonzero out-of-plane momentum $p_{z0}\neq 0$ back to the $p_z=0$ plane. Starting the deflated solver of Sec.~\ref{subsec:deflation} from slightly offset planar roots recovers these out-of-plane saddle pairs without collapsing back to $p_{z0}=0$, allowing us to examine their contribution separately.

Comparing the planar-only (red) and full three-dimensional (blue) curves in Figs.~\ref{fig:attoclockandw2w}(e) and \ref{fig:attoclockandw2w}(f) shows that out-of-plane orbits leave the main angular lobes almost unchanged: in circularly polarized H they produce caustics only near zero momentum [Fig.~\ref{fig:attoclockandw2w}(a)] without visibly altering the $p=0.75\pm0.05$~a.u.\ profile in Fig.~\ref{fig:attoclockandw2w}(e), whereas in bicircular He they add sharp peaks at narrow caustic angles in Fig.~\ref{fig:attoclockandw2w}(f). This behavior highlights the difference between finding an accurate boundary-value root and regularizing the semiclassical amplitude: near a caustic where $J_{\infty}\to 0$, the standard VVG prefactor $|J_{\infty}|^{-1/2}$ diverges even though the trajectory root itself is converged to $\|\mathbf{F}\|_2 < \varepsilon_F$. Because KITE provides the converged orbit positions, actions, and asymptotic derivative matrices $(\mathbf{B}_r,\mathbf{B}_p)$ at each grid point, its output supplies the inputs needed to replace $|J_{\infty}|^{-1/2}$ with uniform Airy or Pearcey approximations near caustics in future work.

\begin{table}[tbp]
\centering
\caption{Wall-clock runtimes of KITE (forward sampling plus planar-orbit root refinement) and three-dimensional QPC-TDSE for the non-axisymmetric benchmarks in Fig.~\ref{fig:attoclockandw2w}, measured on a single compute node with two Intel Xeon Platinum 8358 processors ($2.6$~GHz, $32$ cores each) and $512$~GB of memory.}
\label{tab:runtime}
\small
\begin{tabular}{@{}lrrrrrr@{}}
\toprule
Benchmark case & Forward (s) & Planar refine (s) & KITE total (s) & TDSE $l_{\max}$ & TDSE (s) & Speedup \\
\midrule
Circular H (attoclock) & 632 & 114 & 746 & 48 & 1,256 & $1.68\times$ \\
Bicircular $\omega$-$2\omega$ He & 6,112 & 1,713 & 7,825 & 100 & 79,064 & $10.1\times$ \\
\bottomrule
\end{tabular}
\end{table}

Table~\ref{tab:runtime} compares the wall-clock runtimes of KITE and \textsc{QPC-TDSE} on a compute node equipped with two Intel Xeon Platinum 8358 processors ($2.6$~GHz, $32$ cores each) and $512$~GB of memory; because planar orbits already govern the interference fringes and angular lobes in Fig.~\ref{fig:attoclockandw2w}, the KITE timings report forward sampling plus planar-orbit refinement. For linearly polarized pulses, cylindrical symmetry restricts the TDSE expansion to $m=0$ ($l_{\max}+1$ angular channels rather than $(l_{\max}+1)^2$), so at the near-infrared parameters tested in Figs.~\ref{fig:Hcompare} and \ref{fig:comparison} the $m=0$ TDSE is faster in wall-clock time than KITE's combined forward-sampling and refinement run, where KITE serves primarily to resolve individual interfering trajectory families. Once cylindrical symmetry is broken, however, coupling all $(l_{\max}+1)^2$ magnetic sublevels drives up the TDSE cost rapidly as in Eq.~\eqref{eq:tdse_scaling}, whereas KITE propagates independent trajectories in parallel. Already in the circularly polarized hydrogen attoclock ($l_{\max}=48$, or $2{,}401$ coupled angular channels), KITE finishes in $746$~s ($632$~s for forward sampling and $114$~s for planar refinement) compared with $1{,}256$~s for the three-dimensional TDSE, giving a $1.68$-fold speedup. In counterrotating bicircular helium, where the larger excursion amplitude requires $l_{\max}=100$ ($10{,}201$ angular channels) and an extended radial box, the TDSE runtime increases by a factor of $63$ to $79{,}064$~s ($\approx 22.0$~h), whereas KITE completes in $7{,}825$~s ($6{,}112$~s for forward sampling and $1{,}713$~s for planar refinement, $\approx 2.2$~h), achieving a $10.1$-fold speedup. Planar root refinement accounts for only about $15\%$ and $22\%$ of the total KITE runtime in the two three-dimensional benchmarks, respectively, confirming that analytical Kepler matching and algebraic initial-condition derivatives keep multi-branch root finding inexpensive relative to forward trajectory sampling.

\section{Conclusion \label{sec: conclusion}}
We have developed Kepler-assisted inverse trajectory enumeration (KITE), an exact-Jacobian solver for multi-branch semiclassical boundary-value problems in strong-field ionization. By differentiating the hyperbolic Kepler momentum map analytically, KITE evaluates the asymptotic momentum, regularized Coulomb phase, and sensitivity matrices in $\mathcal{O}(1)$ operations, removing $\mathcal{O}(t^{-1})$ finite-time cutoff errors and speeding up post-pulse tail evaluation by roughly a factor of $380$ compared with adaptive RK45 integration. At the same time, KITE separates the fixed-exit stability matrix $\mathbf{B}_p$ entering the VVG prefactor from the total Jacobian $\mathbf{D}$ needed for Newton root finding: a variational identity for nonautonomous Hamiltonian flows includes the implicit variations of the release time and tunnel exit algebraically from the same $6\times 6$ variational integration, restoring local quadratic Newton convergence without finite-difference trajectory evaluations.

Combined with DBSCAN clustering, trust-region Newton-dogleg steps, and root deduplication, KITE identifies interfering direct and rescattered orbits across multidimensional momentum grids without preassigning orbit classes. Across $17{,}394{,}949$ refinement runs in our two-cycle hydrogen benchmark, $97.12\%$ converge below $\varepsilon_F=10^{-10}$~a.u., with the Newton-converged runs taking a median of two iterations and deduplication retaining $9{,}241{,}955$ distinct trajectories. Comparisons with three-dimensional TDSE simulations for hydrogen, helium, and argon show that KITE overcomes the high-energy sampling bottleneck of forward Monte Carlo binning, reproduces Maslov-phase-sensitive HATI diffraction minima in short-range model potentials, and recovers three-dimensional out-of-plane saddle trajectories in non-axisymmetric fields through symmetry-deflated continuation.

By restricting numerical ODE integration to the finite-time laser pulse and core region while keeping the iteration count per root low, KITE makes orbit-resolved strong-field calculations practical at long wavelengths and in non-axisymmetric three-dimensional polarization geometries---achieving $1.68$-fold and $10.1$-fold wall-clock speedups (with planar-orbit refinement) over three-dimensional TDSE in the hydrogen attoclock and bicircular helium benchmarks, respectively---where $\mathcal{O}(\lambda^9)$ grid-based TDSE simulations become prohibitively expensive. The converged trajectories, actions, Maslov indices, and asymptotic derivative matrices produced by KITE also provide a direct starting point for uniform caustic approximations and nondipole extensions.

\printcredits

\section*{Declaration of competing interest}
The authors declare that they have no known competing financial interests or personal relationships that could have appeared to influence the work reported in this paper.

\section*{Data availability}
Data will be made available on request.

\section*{Acknowledgments}
This work was supported by the National Natural Science Foundation of China (Grants No. 12450405 and No. 12574378). We acknowledge the computing resources provided by the Siyuan-1 cluster at the Center for High Performance Computing, Shanghai Jiao Tong University.

\appendix
\section{Derivatives of the Kepler map \label{appendix}}
In this appendix, gradients of scalar functions are column vectors and derivatives of vector fields use the convention $[\nabla_{\mathbf{x}}\mathbf{v}]_{ij}=\partial v_i/\partial x_j$. Below we list the closed-form gradients and $3\times 3$ derivative matrices of the Kepler invariants at $(\mathbf{r}_f,\mathbf{p}_f)$ needed to evaluate $\mathbf{K}_r=\partial\mathbf{p}_{\infty}/\partial\mathbf{r}_f$ and $\mathbf{K}_p=\partial\mathbf{p}_{\infty}/\partial\mathbf{p}_f$ in $\mathcal{O}(1)$ operations:
\begin{subequations}
\begin{align}
\nabla_{\mathbf{r}_f}p_{\infty}
&=
\frac{Z}{p_{\infty}r_f^3}\mathbf{r}_f ,
&
\nabla_{\mathbf{p}_f}p_{\infty}
&=
\frac{1}{p_{\infty}}\mathbf{p}_f ,
\\[0.5em]
\nabla_{\mathbf{r}_f}G
&=
\frac{2L^2Z}{r_f^3}\mathbf{r}_f
+2p_{\infty}^2\mathbf{p}_f\times\mathbf{L} ,
&
\nabla_{\mathbf{p}_f}G
&=
2L^2\mathbf{p}_f
-2p_{\infty}^2\mathbf{r}_f\times\mathbf{L} ,
\\[0.5em]
\nabla_{\mathbf{r}_f}A
&=
\frac{2p_{\infty}}{G}
\nabla_{\mathbf{r}_f}p_{\infty}
-
\frac{p_{\infty}^2}{G^2}
\nabla_{\mathbf{r}_f}G ,
&
\nabla_{\mathbf{p}_f}A
&=
\frac{2p_{\infty}}{G}
\nabla_{\mathbf{p}_f}p_{\infty}
-
\frac{p_{\infty}^2}{G^2}
\nabla_{\mathbf{p}_f}G ,
\\[0.5em]
\nabla_{\mathbf{r}_f}B
&=
-\frac{Z}{G}
\nabla_{\mathbf{r}_f}p_{\infty}
+
\frac{Zp_{\infty}}{G^2}
\nabla_{\mathbf{r}_f}G ,
&
\nabla_{\mathbf{p}_f}B
&=
-\frac{Z}{G}
\nabla_{\mathbf{p}_f}p_{\infty}
+
\frac{Zp_{\infty}}{G^2}
\nabla_{\mathbf{p}_f}G ,
\end{align}
\begin{align}
\nabla_{\mathbf{r}_f}\mathbf{a}
&=
\left(
p_f^2-\frac{Z}{r_f}
\right)\mathbf{I}
-
\mathbf{p}_f\mathbf{p}_f^T
+
Z\frac{\mathbf{r}_f\mathbf{r}_f^T}{r_f^3},
\\[0.5em]
\nabla_{\mathbf{p}_f}\mathbf{a}
&=
-\mathbf{L}_{\times}
+
\mathbf{r}_f\mathbf{p}_f^T
-
(\mathbf{p}_f\cdot\mathbf{r}_f)\mathbf{I},
\\[0.5em]
\nabla_{\mathbf{r}_f}(\mathbf{L}\times\mathbf{a})
&=
\mathbf{p}_f\mathbf{a}^T
-
(\mathbf{p}_f\cdot\mathbf{a})\mathbf{I}
+
\mathbf{L}_{\times}
\left[
\left(
p_f^2-\frac{Z}{r_f}
\right)\mathbf{I}
-
\mathbf{p}_f\mathbf{p}_f^T
+
Z\frac{\mathbf{r}_f\mathbf{r}_f^T}{r_f^3}
\right],
\\[0.5em]
\nabla_{\mathbf{p}_f}(\mathbf{L}\times\mathbf{a})
&=
(\mathbf{r}_f\cdot\mathbf{a})\mathbf{I}
-
\mathbf{r}_f\mathbf{a}^T
+
L^2\mathbf{I}
-
\mathbf{L}\mathbf{L}^T
+
(\mathbf{L}\times\mathbf{r}_f)\mathbf{p}_f^T
-
(\mathbf{p}_f\cdot\mathbf{r}_f)\mathbf{L}_{\times},
\end{align}
\end{subequations}
where $\mathbf{L}_{\times}$ is the skew-symmetric matrix satisfying $\mathbf{L}_{\times}\mathbf{v}=\mathbf{L}\times\mathbf{v}$,
\[
\mathbf{L}_{\times}
=
\begin{pmatrix}
0 & -L_z & L_y \\
L_z & 0 & -L_x \\
-L_y & L_x & 0
\end{pmatrix}.
\]







\bibliographystyle{elsarticle-num}

\bibliography{ref}



\end{document}